%% file: rrst.tex
\documentclass{article} 
\usepackage{preprint,times}

\input{math_commands.tex}

\usepackage{url}
\usepackage{float}
\usepackage{graphicx}
\usepackage{amsmath,amssymb,amsthm}
\usepackage{booktabs}
\usepackage{multirow}
\usepackage{array,tabularx}
\usepackage{xcolor}
\usepackage{microtype}
\usepackage{enumitem}
\usepackage{hyperref}
\hypersetup{hidelinks,pdftitle={RRST: Recurrent Relational Stock Transformer for Cross-Sectional Stock Ranking},pdfauthor={Xu Ouyang}}

\theoremstyle{plain}
\newtheorem{theorem}{Theorem}
\newtheorem{proposition}{Proposition}
\newtheorem{corollary}{Corollary}
\newtheorem{lemma}{Lemma}
\theoremstyle{definition}

\newcommand{\rrst}{RRST}
\newcommand{\Tc}{T_c}
\newcommand{\ic}{\mathrm{IC}}
\newcommand{\laf}{\emph{no levels}}
\graphicspath{{figures/}}
\newcommand{\qa}[2]{\par\addvspace{.65\baselineskip}%
  \noindent\textbf{Q#1. #2}\par\nobreak\smallskip\noindent\ignorespaces}

\title{RRST: Recurrent Relational Stock Transformer\\for Cross-Sectional Stock Ranking}

\author{{\large\bf Xu Ouyang} \\
University of Chicago \\
\texttt{xouyang3@uchicago.edu}}

\begin{document}

\maketitle
\raggedbottom

\begin{abstract}
Cross-sectional stock ranking orders hundreds of stocks by their next-day return, and the public benchmarks judge the
order two ways: by the correlation of scores with returns over the whole universe, and by the return of the few
stocks at the top. We present the Recurrent Relational Stock Transformer (\rrst), one recurrent cell that steps over
the last days of a window and carries two states per stock: a stock state that carries each stock's representation from one day to the next through a per-channel
retention spread over timescales, so that recent days dominate while longer memory is kept, and a relation state holding each
stock's loadings on latent factors, trained by an auxiliary loss to explain the next day's cross-section and consumed
by the scoring layer as risk exposures. A scoring layer assembles one score for both kinds of metric. On the two public benchmark families, \rrst\ is above all 24
methods reported on NASDAQ and NYSE in cumulative return and Sharpe ratio (SR $4.48$ and $7.02$ against the best
published $2.32$ and $2.35$) and above StockMixer on all four of its metrics on the same markets, with every
hyperparameter chosen by a validation-only rule; the ablation locates the consistent top-of-ranking gain in the
relation state used as exposures. We also prove that the benchmarks' price normalisation, by each stock's maximum
over the whole series, encodes the future, measure what that column is worth, and report every result with and without the level inputs: NASDAQ and NYSE stay above every published
top-of-ranking result in both settings, and S\&P500 gains in IC and ICIR with the level inputs.
\end{abstract}

\section{Introduction}
Every trading day a cross-sectional model looks at a few hundred stocks and orders them. Two families of public
benchmarks judge that order: one by the cumulative return and Sharpe ratio of buying the five best-ranked stocks each
day \citep{feng2019temporal,wang2025pretraining}, the other by the daily correlation of scores with returns together
with top-of-ranking precision \citep{fan2024stockmixer}. Twenty-odd architectures have been evaluated on them
\citep{sawhney2021stock,xia2024ci,li2024tsprank,wang2025pretraining}, and three things stand out. First, in the
methods evaluated on them, the relations between stocks are either supplied in advance as fixed graphs or recomputed
from scratch every day by attention over the cross-section; neither carries an estimate of the structure from one
day to the next and revises it. Second, where recurrence over days is used at all, its state is
largely overwritten at each step; on a cell of that kind we measure that the gradient reaching the state after the
first step is $0.3\%$ of that at the last step, against $6\%$ for ours. Third, the
benchmarks judge one score two ways, by its correlation with returns and by the very top of the ranking, and the two do not reward the same forecast.

\begin{figure}[t]
\centering
\includegraphics[width=0.8\linewidth]{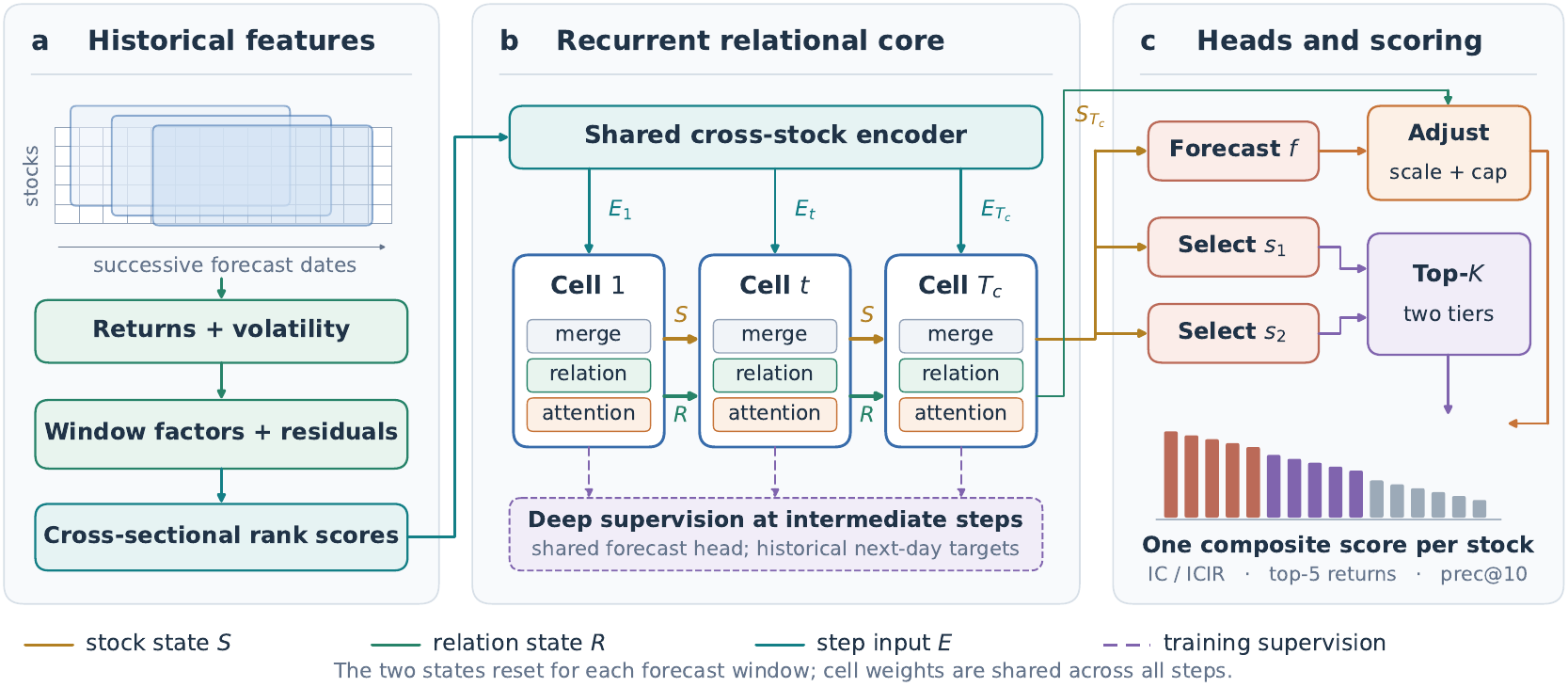}
\caption{\rrst\ overview. (a) Overlapping historical sub-windows produce risk features and cross-sectional ranks.
(b) Shared cells carry stock and relation states; dashed paths indicate training supervision.
(c) Final states feed the heads and exposure-adjusted composite score.}
\label{fig:overview}
\end{figure}

\rrst\ (Figure~\ref{fig:overview}) is built around these three points. A single recurrent cell steps over the last
$\Tc$ days of a window and carries a \emph{stock state} $S_t$ and a \emph{relation state} $R_t\in\mathbb{R}^{N\times r}$,
each stock's loadings on $r$ latent factors. The stock state has a per-channel retention initialised over a spread
of timescales, so that its temporal Jacobian keeps a term that no decoder can remove;
the relation state is trained by a \emph{relation loss} to explain the next day's cross-section, biases the
cross-stock attention, and is consumed by the scoring layer as the risk exposures the forecast is adjusted for. Each
step reads a sub-window that is historical as of its own day, with a risk model refitted on it, and is trained to
forecast the day after it; both states are re-initialised for every prediction window, so the recurrence carries
structure within a window rather than indefinitely across dates. A scoring layer assembles one score for the two
kinds of metric from the exposure-adjusted forecast and two selection heads.

Three findings frame the paper. \rrst\ is above all 24 methods reported on NASDAQ and NYSE in cumulative return and
Sharpe ratio, and above StockMixer on all four of its metrics on the same markets, under a validation-only selection rule. The ablation locates the one gain that is consistent
across markets in the relation state used as exposures; cross-stock attention pays on NASDAQ, the leaky cell's
advantage there lies within the noise of one test year, on NYSE the arms without them earn more return, and no
module removal lowers the IC by more than $0.003$. The audit proves that the files' full-series normalisation encodes the future and measures what the column is worth; without
it, \rrst\ stays above every published top-of-ranking result on NASDAQ and NYSE, while S\&P500 shows no clear predictive gain.

\textbf{Contributions.}
(i) \emph{A recurrence over trading days for cross-sectional models}: one cell that attends over stocks within a day
and carries $N$ per-stock states through a leaky multi-timescale update, with an exact decomposition of its temporal
Jacobian into the retention's own term and what the decoder learns (Theorem~\ref{thm:gradient}).
(ii) \emph{A relation state with its own objective}, a recurrent estimate of each stock's factor loadings trained to be a forward-looking factor model of the day being predicted and used as the exposures of the scoring layer, where the ablation locates the gain; and \emph{a scoring layer for two kinds of
metric}, with the identity that says why they reward different things.
(iii) \emph{Results and an audit}: above every published method on both families on NASDAQ and NYSE; a proof of what
the future-normalised level reveals, its measured worth, and every result with and without it.

\section{Related work}
\textbf{Cross-sectional stock ranking.} \citet{feng2019temporal} introduced the NASDAQ/NYSE benchmark with temporal
graph convolution over industry and Wiki relations and a pairwise ranking loss. Subsequent methods use hypergraph
attention \citep{sawhney2021stock,xia2024ci}, long--short pattern transformers \citep{wang2022adaptive}, data-axis
transformers \citep{yoo2021accurate}, market-guided transformers \citep{li2024master}, bilinear ranking
\citep{li2024tsprank}, and specialised pre-training \citep{wang2025pretraining}. StockMixer \citep{fan2024stockmixer}
and TimeMixer \citep{wang2024timemixer} are mixing-based references; \rrst\ uses no external relation data.

\textbf{Recurrent architectures.} Repeated Jacobians can attenuate or amplify recurrent gradients
\citep{pascanu2013difficulty}. Gated recurrent networks \citep{hochreiter1997long,cho2014learning} and structured or
diagonal state-space models \citep{gu2022efficiently,orvieto2023resurrecting,gu2023mamba} provide mechanisms for
controlling memory. Feedback and recurrent-memory transformers reuse earlier representations
\citep{fan2020addressing,bulatov2022recurrent}. The Recurrent Looped Transformer \citep{zhang2026recurrent} connects
a parallel causal encoder and recurrent decoder through a gated state merge. \rrst\ adopts this merge structure
across trading days, adds a per-channel leaky stock-state update, and maintains a second recurrent state for relations.
Each ingredient has a precedent; \rrst's contribution is their integration for a cross-section of stocks, with an
analysis and an ablation of what each adds.

\textbf{Inducing attention, risk models, and leakage.} Two-hop attention through learned queries follows the inducing
point construction of the Set Transformer \citep{lee2019set}. Forecast neutralisation and factor models are standard
tools in portfolio analysis \citep{grinold2000active,connor1986performance,fama1993common}; reversal and momentum are
established cross-sectional signals \citep{jegadeesh1990evidence,jegadeesh1993returns}. Nonlinear factor exposures also appear in autoencoder asset pricing models \citep{gu2021autoencoder}. Data leakage and
backtest overfitting are longstanding evaluation concerns \citep{kaufman2012leakage,bailey2014pseudo,lopez2018advances}.
Section~\ref{sec:audit} gives a precise instance.

\section{Problem setting}
\label{sec:setting}
Let $X_{t,i}\in\mathbb{R}^F$ contain the observations of stock $i$ on day $t$, with a validity flag, closing price
$P_{t,i}$, and return $y_{t,i}=P_{t,i}/P_{t-1,i}-1$. A model maps the $W$ days ending on day $t-1$ to scores
$s_t\in\mathbb{R}^N$; \emph{non-anticipation} requires that $s_t$ depend on days $\le t-1$ only, which row indexing
alone does not ensure when preprocessing uses future data.

The benchmarks report mean daily Pearson correlation $\ic=\mathrm{mean}_t\ic_t$, its ratio to daily standard
deviation $\mathrm{ICIR}=\mathrm{mean}_t\ic_t/\mathrm{std}_t\ic_t$, and precision among the ten highest-scored
eligible stocks, where a hit is $y_{t,i}\ge0$. For the daily equal-weight top-5 return $\rho_t$, they report
$\mathrm{IRR}=\prod_t(1+\rho_t)-1$ and $\mathrm{SR}=\sqrt{252}\,\mathrm{mean}_t\rho_t/\mathrm{std}_t\rho_t$.
The evaluators' own conventions are kept (Appendix~\ref{app:qa}, Q18); the identities of Section~\ref{sec:analysis}
refer to a specified cross-section.

\section{Method}
\label{sec:method}
Notation: $\Tc$ core steps, $L$ the lookback of one step, $d$ the state width, $r$ the relation width. The raw window
spans $L+\Tc-1$ days.

\subsection{Historical sub-windows and their risk model}
\label{sec:risk}
Core step $j\in\{0,\dots,\Tc-1\}$ reads the $L$ days ending on window day $j+L-1$ and is responsible for predicting
day $j+L$:
\begin{equation}
z^{(j)}=\Phi\big(X_{[j,\,j+L)}\big),\qquad j=0,\dots,\Tc-1,
\label{eq:subwindow}
\end{equation}
so no step reads a row after its own forecast origin. $\Phi$ first fits a risk model on the sub-window alone: log returns $\rho_{t,i}=\log(P_{t,i}/P_{t-1,i})$,
closes recovered from moving-average columns where the file has them ($P_{d-k}=P_d-k(\mathrm{MA}_k[d]-\mathrm{MA}_k[d-1])$,
which lengthens the return history within the sub-window), a volatility $v_i$, the $k$ leading statistical factors
$\psi\in\mathbb{R}^{L_h\times k}$ as the top eigenvectors of the $L_h\times L_h$ Gram matrix of volatility-standardised returns
(over the $L_h$ available return observations, so they do not depend on stock order), least-squares loadings $B=\rho^\top\psi$ and residual returns
$\varrho=\rho-\psi B^\top$. From these it builds, per stock, the feature groups of Table~\ref{tab:groups}: window-relative values, the last return and residual return, the level columns,
volatility and return shares, a reversal-strength pair, characteristics (standardised last moves, market beta, residual
variance share) and, when the file has open/high/low/volume, scale-free combinations of them. Every feature is then
replaced by its rank among the stocks valid on that day, mapped to a fixed rank scale, optionally through the
normal quantile, so the network sees only cross-sectional orderings. The only group that is not a function of returns
or ratios is the level group (c), the file's own values on the last day, whose ordering can still carry the future
information of Section~\ref{sec:audit}.

\subsection{The recurrent cell}
\label{sec:cell}
\begin{figure}[t]
\centering
\includegraphics[width=0.75\linewidth]{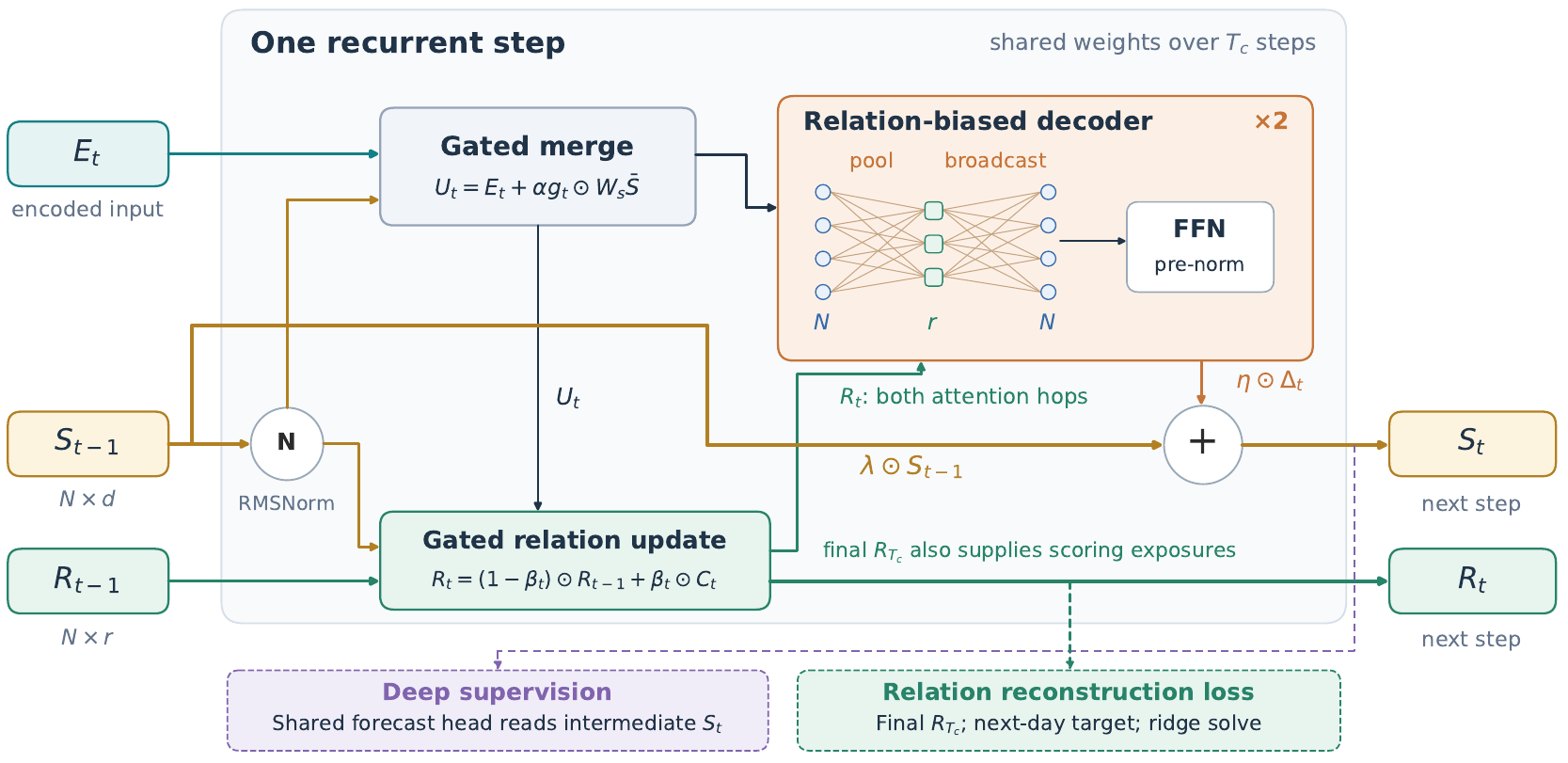}
\caption{The recurrent cell. The gated merge feeds the relation update, and the relation state biases both attention hops.
The decoder update and stock carry form $S_t$ (Eqs.~\ref{eq:merge}--\ref{eq:leaky}). Dashed paths show the
intermediate forecast and final relation objectives. $C_t=\tanh(\mathrm{MLP}[U_t;\bar S])$.}
\label{fig:cell}
\end{figure}

The $\Tc$ feature vectors are embedded and passed through a cross-stock encoder in parallel. There is no temporal input
or position embedding: order is carried by the recurrence alone. For $t=1,\dots,\Tc$ (Figure~\ref{fig:cell}), with $\bar S=\mathrm{RMSNorm}(S_{t-1})$ \citep{zhang2019root},
\begin{align}
U_t&=E_t+\alpha\,\sigma(W_g[E_t;\bar S])\odot W_s\bar S, \label{eq:merge}\\
\beta_t&=\sigma(W_\beta[U_t;\bar S;R_{t-1}]),\qquad R_t=(1-\beta_t)\odot R_{t-1}+\beta_t\odot\tanh(\mathrm{MLP}[U_t;\bar S]), \label{eq:relation}\\
\Delta_t&=\mathrm{Dec}(U_t;R_t),\qquad S_t=\lambda\odot S_{t-1}+\eta\odot\Delta_t. \label{eq:leaky}
\end{align}
Eq.~\ref{eq:merge} is how the previous stock state enters the current representation, the gated merge of the
Recurrent Looped Transformer \citep{zhang2026recurrent} applied across days; Eq.~\ref{eq:relation} evolves
the relation state, whose gate $\beta_t$ is produced from the current step, so the structure adapts within the window
while being carried across steps. The decoder is a two-hop attention through the $r$ factors followed by a pre-norm feed-forward
block: in hop 1 factor $k$ pools the stocks with weights
$\mathcal A_{kj}=\mathrm{softmax}_j\!\big(q_k^\top K_j/\sqrt{d_h}+\lambda_{\mathrm{in}}R_{jk}\big)$, in hop 2 stock $i$ reads the
factors with $\mathcal B_{ik}=\mathrm{softmax}_k\!\big(Q_i^\top K'_k/\sqrt{d_h}+\lambda_{\mathrm{out}}R_{ik}\big)$; the relation
state biases both hops. Eq.~\ref{eq:leaky} is a per-channel diagonal recurrence with retention $\lambda\in(0,1)^d$
and gain $\eta$; $\lambda_i$ is initialised log-uniformly over $[0.05,0.95]$ across the $d$ channels, and
$\eta_i$ is initialised to $0.5$. Both are learned, with $\lambda$ constrained by a sigmoid and $\eta$ unconstrained.
Setting $\lambda=0$ gives the overwriting cell: dependence on $S_{t-1}$ then survives only through the merge and the relation state.

\subsection{Heads and the scoring layer}
\label{sec:scoring}
A shared RMSNorm and bias-free linear map read $S_{\Tc}$ to produce a forecast $f$, selection scores $s_1,s_2$,
and an auxiliary output. The outputs are centred over valid stocks, which makes score-proportional weights
dollar-neutral but not the long-only top-$K$ portfolio.

Let $Z_t$ contain standardised log volatility, its square, and optionally ranked historical momentum; let $B_t$
contain the selected statistical factor loadings. Write $\mathcal N_G(f)$ for the residual from regressing $f$ on
$[\mathbf1,G]$. The implementation uses a small ridge term for these solves and forms
\begin{align}
e^{(B)}_t&=(1-\gamma)\mathcal N_{Z_t}(f_t)+\gamma\mathcal N_{[Z_t,B_t]}(f_t),\nonumber\\
e_t&=(1-\gamma_R)e^{(B)}_t+\gamma_R\mathcal N_{[Z_t,B_t,R_{\Tc}]}(f_t).
\label{eq:neutral}
\end{align}
The first selection head optionally undergoes the same full-exposure regression at strength $\gamma_R$. We call $e_t$
the \emph{exposure-adjusted forecast}; exact orthogonality holds for full-strength, unregularised projection, not
for the implemented partial adjustment.

The scoring layer standardises $e_t$, caps its upper tail at $c$, and assigns the top $K$ slots in two tiers.
The first $\lceil K/2\rceil$ stocks are selected by $s_1$, trained on volatility-scaled returns $y/v^p$;
the remaining slots are selected by $s_2$, trained on the event $y\ge0$. Slot $s$ receives
$c+\delta(K-s+1)/K$, ensuring that selected stocks outrank the capped forecast
(Lemma~\ref{lem:scoring}). With $K=10$ the first tier determines top-5 returns and both
tiers precision@10; IC and ICIR read the composite score, splice included.

\subsection{Training}
\label{sec:training}
The loss combines negative daily IC of the exposure-adjusted forecast, two selection losses, and deep supervision
\citep{lee2015deeply}: the \emph{same} forecast head reads every state, and the state after step $j$ is trained on the
return of the day after step $j$,
\begin{equation}
\mathcal{L}_{\text{deep}}=-\frac{1}{\sum_j w_j}\sum_{j=0}^{\Tc-2}w_j\,\ic\big(e(S_{j+1}),\,y_{j+L}\big),\qquad w_j=\min(1,(j+1)/2).
\label{eq:deep}
\end{equation}
For $j\le\Tc-2$ the target day $j+L$ lies inside the window, so only the last step's target is the day being
predicted. Eq.~\ref{eq:deep} requires the historical row boundaries in
Eq.~\ref{eq:subwindow}: with whole-window features, step $j$'s input would already contain its own target.
The relation state receives an auxiliary reconstruction objective: with $\tilde y_t\in\mathbb{R}^N$ the next-day returns divided by the
model's volatility estimate, clipped and centred over the valid stocks, and $P_R$ the orthogonal projector onto the
column span of $R$, the \emph{relation loss} is the share of the cross-section the $r$ learned loadings leave
unexplained, $\mathcal{L}_{\text{rel}}=\|(I-P_{R_{\Tc}})\tilde y_t\|^2/\|\tilde y_t\|^2$
\refstepcounter{equation}(\theequation)\label{eq:relloss}, with the volatility estimate detached. Gradients reach the relation state and its upstream network parameters.
Proposition~\ref{prop:relation} says what it trains; how the loss and the use of $R_{\Tc}$ in the scoring layer were
chosen, on validation data among 23 candidates, is recorded in Appendix~\ref{app:relation}.
Further terms
are differentiable stand-ins for the two top-of-ranking metrics on the selection scores, an optional ListNet term
\citep{cao2007learning} on $s_1$, and an auxiliary output trained on the next-day return net of the forecast's own
exposures. Training uses AdamW \citep{loshchilov2019decoupled} with a one-cycle schedule \citep{smith2019super}, 25
epochs, batches of 16 randomly shuffled forecast dates with a random half sub-universe of stocks each, gradient
clipping and an exponential moving average of the weights, which is what is evaluated; training-only runs report the
epoch with the lowest validation loss, refitted runs the epoch count of their training-only run.

\subsection{Hyperparameter selection}
\label{sec:selection}
One model design serves every dataset; a few hyperparameters (the target $p$ of $s_1$ and the ListNet term, the
risk model's number of statistical factors and volatility statistic, and on S\&P500 also the optional input and loss
groups, the lookback, the training length and $\gamma_R$) are chosen per dataset by a rule that reads validation
data only. Each candidate is trained with several seeds and the winner maximises
$J=\min_q\,(\text{validation }q)/(\text{reference }q)$ over the reported metrics $q$, the reference being the
published value the comparison has to beat, ties within $0.01$ going to the higher validation IC. Whether to refit on
training plus validation days is decided one year earlier, with every split moved one period back; on S\&P500 every
candidate is scored on two validation years. No candidate test metric enters the rule (Appendix~\ref{app:selection}).

\section{Theoretical analysis}
\label{sec:analysis}
Proofs are in Appendix~\ref{app:proofs}; where the released implementation departs from the object a statement
names, we say so next to it.

\paragraph{The input map.} Let $\mathcal D$ rescale a stock's price columns by $\theta_i>0$ and its volume group by $\vartheta_i>0$.
\begin{proposition}[Invariances of the input map]
\label{prop:invariance}
Let $\Phi_0$ be the feature map without the level group (c), with the validity and close-recovery decisions held
fixed and no absolute floors. Then $\Phi_0(\mathcal DX)=\Phi_0(X)$ for every such $\mathcal D$; and, with or without group (c), the
rank scores of a feature are invariant to any strictly increasing transformation applied to it across the stocks of
a day. With group (c) included, $\Phi$ is not invariant to $\mathcal D$.
\end{proposition}
Under these assumptions, per-stock normalisers cancel from the remaining features. The released $\Phi$ also uses
absolute floors and a recovery acceptance window ($10^{-6}<P_{\mathrm{recovered}}<1.05$), whose decisions can depend
on scale. Removing the explicit level group therefore defines a \laf\ ablation, not a certificate of
implementation-level non-anticipation; the effect of these numerical decisions has not been quantified.

\paragraph{The recurrence.} Stack the per-stock coordinates of $S_k$ and $R_k$ into the joint state
$x_k=(\mathrm{vec}(S_k),\mathrm{vec}(R_k))$ and let $G_k=\partial x_k/\partial x_{k-1}$. Write $G_k=A_k+\Xi_k$, where
$A_k=\mathrm{diag}\big(I_N\otimes\Lambda,\ \mathrm{diag}(1-\beta_k)\big)$ is the \emph{carry}, the part of the update
that is diagonal in both states, and $\Xi_k$ collects every path through the merge, the decoder and the relation gate.
\begin{theorem}[Direct path of the leaky recurrence]
\label{thm:gradient}
Let $t<T$ and $m=T-t$. (i) $\partial x_T/\partial x_t=\prod_kA_k+\mathcal X$, where $\mathcal X$ is the sum of all
products with at least one $\Xi_k$ factor, and for every stock coordinate $\nu$ in channel $i$,
$[\prod_kA_k]_{\nu\nu}=\lambda_i^{\,m}$, a term set by the retention alone. (ii) For an overwriting update ($\lambda=0$)
the stock block of $\prod_kA_k$ vanishes, so every term of the stock-to-stock block of the Jacobian contains a
$\Xi_k$ factor. (iii) If $\|\Xi_k\|_2\le\varepsilon$ for all $k$ and $\bar a=\max_k\|A_k\|_2$, then
$\|\partial x_T/\partial x_t\|_2\le(\bar a+\varepsilon)^m$ and
$\big|[\partial x_T/\partial x_t]_{\nu\nu}\big|\ge\lambda_i^{\,m}-\big[(\bar a+\varepsilon)^m-\bar a^{\,m}\big]$.
\end{theorem}
Parts (i) and (ii) are identities: the leaky cell keeps, in every stock channel, a gradient path of size
$\lambda_i^{T-t}$ from the state after step $t$ to the final state that passes through the decoder at no step, whatever the
decoder learns, and the overwriting cell keeps none. Part (iii) is the two-sided bound; it needs the learned feedback
to be small, which we do not enforce, so it says what (i) guarantees and what is left to training; the measured
counterpart is in Section~\ref{sec:probe}. Deep supervision adds to every step a loss term whose gradient passes
through no temporal Jacobian (Corollary~\ref{cor:deep}). The carry coefficients are
geometric: over the $\Tc=8$ steps of a window, channel $i$ averages over an effective $n_i(8)\in[1.1,7.9]$ steps and
gives the last step the share $\omega_i=(1-\lambda_i)/(1-\lambda_i^8)$, on average $0.70$ over the initial spread against
$0.18$ for a shared $\lambda=0.9$ (Proposition~\ref{prop:share}): recency and long memory sit in different channels.

\paragraph{The cross-stock attention.} For each head, the product $\mathcal M_h=\mathcal B_h\mathcal A_h\in\mathbb R^{N\times N}$ of its two
softmax weight matrices is row-stochastic, has rank at most $r$, is non-expansive in $\ell_\infty$, costs $O(Nrd)$
and depends on $R_t$ through both hops, and the model is equivariant to stock permutations when the prior $R_0$ is
permuted alongside (Proposition~\ref{prop:mixing}); the relation state thus controls a rank-$r$ mixing of the
cross-section, a statement about the attention weights, not the decoder's Jacobian.

\begin{proposition}[What the relation loss trains]
\label{prop:relation}
Let $\hat y_t=\tilde y_t/\|\tilde y_t\|$ for nonzero $\tilde y_t$, and let
$\Sigma_t=\mathbb E[\hat y_t\hat y_t^\top\mid\mathcal F_t]$, the conditional second moment of the direction of the
next day's standardised cross-section given the window $\mathcal F_t$ the cell reads, have eigenvalues
$\mu_1\ge\cdots\ge\mu_N$. For every rank-$r$, $\mathcal F_t$-measurable loading matrix $R$ with exact orthogonal
projector $P_R$, $\mathbb E[\mathcal L_{\mathrm{rel}}(R)\mid\mathcal F_t]=1-\mathrm{tr}(P_R\Sigma_t)\ge1-\sum_{k\le r}\mu_k$,
with equality exactly when the column span of $R$ is a leading $r$-dimensional eigenspace of $\Sigma_t$ (unique when
$\mu_r>\mu_{r+1}$). For $u$ orthogonal to $R$ and $\tilde y_t=Ra_t+\epsilon_t$, $u^\top\tilde y_t=u^\top\epsilon_t$.
\end{proposition}
The relation loss thus makes $R_{\Tc}$ a \emph{forward-looking} factor model, estimated from the window alone,
whereas the factors of Section~\ref{sec:risk} are the backward-looking ones of the window's own returns, and a
forecast made orthogonal to $R_{\Tc}$ earns none of the learned factors' variance. The implementation solves a
ridge-regularised projection ($10^{-2}$) jointly with the other losses, so we read $R$ as predictive loadings rather
than as identified economic factors (the long-only top-$K$ portfolio is not made factor-neutral by it).

\paragraph{The objective.} For a specified cross-section, let $\tilde s_t=(s_t-\bar s_t\mathbf1)/\|s_t-\bar s_t\mathbf1\|$
be the unit-norm, dollar-neutral weights proportional to the centred scores and $D_t=\|y_t-\bar y_t\mathbf1\|$ the
day's return dispersion. The return of the portfolio $\tilde s_t$ is $\tilde s_t^\top y_t=\ic_tD_t$
(Proposition~\ref{prop:ic}): maximising the mean IC maximises the dispersion-scaled return
of the score-weighted long--short portfolio, ICIR is that portfolio's daily Sharpe ratio when $D_t$ is constant, and
the equal-weight top-$K$ return is not a function of $\ic_t$. Hence the two kinds of head: the IC loss is a return
objective for a portfolio holding every stock in proportion to its score, whereas the top-$K$ metrics reward a
nonlinear functional of the ranking, for which the selection heads and the tiered splice are built.
Exposure adjustment removes the specified exposures from that payoff (Proposition~\ref{prop:neutral}); whether it
raises ICIR or Sharpe ratio is left to the validation rule that selects $\gamma$ and $\gamma_R$.

\section{Experiments}
\label{sec:experiments}

\paragraph{Data and protocol.} We use the released files and chronological splits of both benchmark families. The
stock-selection benchmark \citep{wang2025pretraining} has NASDAQ (1026 stocks) and NYSE (1737) from
\citet{feng2019temporal}, 2013--2017, with 25 daily columns (open, high, low, close, volume and their 5/10/20/30-day
averages); its two other markets are not released. The StockMixer benchmark \citep{fan2024stockmixer} has the five
close columns for NASDAQ and NYSE and open/high/low/volume/close for S\&P500 (474 stocks, 2016--2022, test 2021-01 to
2022-05). The NASDAQ/NYSE files of the two families are the same prices and test year, not independent replications
(Appendix~\ref{app:data}). In both families every price column is divided by the stock's maximum over the whole series, test period
included, so every published number on them, including StockMixer's and those of the two SSPT variants and the 22 other methods on the stock-selection benchmark, is obtained
with information about the test period (Section~\ref{sec:audit} measures it). The rows and columns marked \laf\
remove the level inputs, the only inputs carrying this normaliser, and show what the model extracts from the past
alone; where the leaked column pays, above all in the correlation metrics, they are expected to fall below the
as-given numbers.

Main results average three independently trained seeds, without ensembling. Training-only runs select the epoch with
the lowest validation loss; the S\&P500 refit uses the epoch count of its training-only run, the decision to refit having been taken one fold earlier. On NASDAQ and NYSE the models are therefore
fitted on fewer days than the stock-selection benchmark's own entries, which are fitted on training plus
validation days \citep{wang2025pretraining}. Reference results are the published tables, not
reruns with our feature map, losses or scoring layer. Standard errors in Table~\ref{tab:se} describe variability
across seeds; Tables~\ref{tab:boot} and~\ref{tab:pairboot} add block-bootstrap intervals over the test days for the
main results and for the ablation differences. Default dimensions are $\Tc=8$,
$L=64$, $d=64$ and $r=16$, about $2.2\times10^5$ parameters and 3--12 minutes per run on an RTX 3090.

\subsection{Main results}
\label{sec:results}
\begin{table}[t]
\begin{minipage}[t]{0.45\linewidth}
\caption{Stock-selection benchmark \citep{wang2025pretraining}: top-5 IRR and SR on the test year against its
Table~2 (24 methods; best other: CI-STHPAN). \rrst: mean of 3 seeds (s.e.\ in Table~\ref{tab:se}); last column: no
level inputs.}
\label{tab:sspt}
\centering
\scriptsize
\renewcommand{\arraystretch}{0.95}
\setlength{\tabcolsep}{3pt}
\begin{tabular}{llccccc}
\toprule
& & \multicolumn{2}{c}{SSPT} & Best & & \rrst, \\
& & ind & comb & other & \textbf{\rrst} & \laf \\
\midrule
\multirow{2}{*}{NASDAQ} & IRR & 0.74 & 0.82 & 0.66 & $\mathbf{0.90}$ & $1.02$ \\
 & SR & 2.32 & 2.25 & 2.01 & $\mathbf{4.48}$ & $4.65$ \\
\midrule
\multirow{2}{*}{NYSE} & IRR & 0.41 & 0.60 & 0.79 & $\mathbf{0.92}$ & $1.24$ \\
 & SR & 2.11 & 2.35 & 2.14 & $\mathbf{7.02}$ & $5.65$ \\
\bottomrule
\end{tabular}
\end{minipage}\hfill
\begin{minipage}[t]{0.53\linewidth}
\caption{StockMixer benchmark \citep{fan2024stockmixer}, its files and splits: IC, ICIR, prec@10 and top-5 SR on the
test period. \rrst: mean of 3 seeds (s.e.\ in Table~\ref{tab:se}); bold: above the published StockMixer value.}
\label{tab:mixer}
\centering
\scriptsize
\renewcommand{\arraystretch}{0.95}
\setlength{\tabcolsep}{3pt}
\begin{tabular}{llcccc}
\toprule
Dataset & Model & IC & ICIR & prec@10 & SR \\
\midrule
\multirow{3}{*}{NASDAQ} & StockMixer & 0.0430 & 0.501 & 0.545 & 1.47 \\
 & \rrst & $\mathbf{0.0598}$ & $\mathbf{1.108}$ & $\mathbf{0.613}$ & $\mathbf{2.71}$ \\
 & \rrst, \laf & $0.0213$ & $0.368$ & $\mathbf{0.610}$ & $\mathbf{3.04}$ \\
\midrule
\multirow{3}{*}{NYSE} & StockMixer & 0.0290 & 0.351 & 0.539 & 1.45 \\
 & \rrst & $\mathbf{0.0614}$ & $\mathbf{1.328}$ & $\mathbf{0.746}$ & $\mathbf{6.05}$ \\
 & \rrst, \laf & $\mathbf{0.0356}$ & $\mathbf{0.744}$ & $\mathbf{0.740}$ & $\mathbf{6.79}$ \\
\midrule
\multirow{3}{*}{S\&P500} & StockMixer & 0.0410 & 0.262 & 0.551 & 1.59 \\
 & \rrst & $\mathbf{0.0473}$ & $\mathbf{0.485}$ & $0.547$ & $1.47$ \\
 & \rrst, \laf & $0.0065$ & $0.061$ & $0.528$ & $-0.11$ \\
\bottomrule
\end{tabular}
\end{minipage}
\end{table}

Table~\ref{tab:sspt} places \rrst\ above every one of the 24 methods reported by \citet{wang2025pretraining} on both
NASDAQ and NYSE, on both metrics. The Sharpe ratio is the larger effect: $4.48$ against the best published $2.32$ on
NASDAQ and $7.02$ against $2.35$ on NYSE, and every seed on both markets is above every published SR
(Table~\ref{tab:se}). The cumulative return rises from $0.82$ to $0.90$ on NASDAQ and from $0.79$ to
$0.92$ on NYSE; the NASDAQ margin is within one seed standard error ($0.09$), and we read it as level or above, not
more. Table~\ref{tab:mixer} makes the same point on the second family with StockMixer's own five close columns: on
NASDAQ and NYSE \rrst\ is above StockMixer on all four metrics, with IC $0.060$ and $0.061$ against $0.043$ and
$0.029$ and ICIR $1.11$ and $1.33$ against $0.50$ and $0.35$. On S\&P500, where the validation rule set $\gamma_R=0$, it is above on IC and ICIR ($0.047$ and $0.49$ against $0.041$ and $0.26$) and
level on prec@10 and SR ($0.547$ against $0.551$; $1.47\pm0.06$ against
$1.59$; Section~\ref{sec:sp500}). Appendix~\ref{app:glance} draws both tables and gives
block-bootstrap intervals over the test days (Table~\ref{tab:boot}).

The \laf\ columns and rows remove the explicit level group, subject to the preprocessing qualifications of
Proposition~\ref{prop:invariance}. On the stock-selection benchmark the reported means remain strong: IRR $1.02$
and $1.24$ and SR $4.65$ and $5.65$, above every published method on both markets, so the top-of-ranking result does
not rest on the leaked column. On the StockMixer files NYSE stays above StockMixer on all four metrics; NASDAQ keeps
precision and Sharpe ratio ($0.610$, $3.04$) and gives up the IC the level columns carried ($0.021$ against $0.060$);
on S\&P500 the IC falls to $0.007$.

\subsection{Analysis of the recurrence and the relation state}
\label{sec:probe}
\paragraph{Gradient propagation.} Theorem~\ref{thm:gradient} says the state path keeps a decoder-free term and
Proposition~\ref{prop:share} that the last step should still dominate. On the trained models (Table~\ref{tab:probe},
Appendix~\ref{app:probe}) the share of the forecast's gradient reaching the eight core steps' inputs rises from
$0.01$--$0.10$ at the oldest step to $0.49$--$0.63$ at the newest, and the state path retains 5--12\% of its gradient
norm over seven steps; the overwriting cell, which Theorem~\ref{thm:gradient}(ii) leaves without a decoder-free path,
retains $0.28\%$, and the shared retention $\lambda\equiv0.9$ retains $47\%$ but weighs the initial state $40\times$ the
last step's input. The recurrence is recency-weighted and trainable; the probe does not verify the condition of
Theorem~\ref{thm:gradient}(iii).

\paragraph{Relation state under ranking losses alone.} We first probe models trained without the relation loss and
with $\gamma_R=0$ (three seeds per market, validation days). The same-industry share among a stock's ten nearest
neighbours in $R$-space is at chance ($0.040$ against $0.037$ on NASDAQ, $0.028$ against $0.021$ on NYSE), and
the projection onto $\mathrm{span}(R_{\Tc})$ explains
$4.0\%$ and $4.6\%$ of the next day's standardised cross-section, against $1.6\%$ and $0.9\%$ for random loadings
and $11.5\%$ and $13.6\%$ for sixteen window-PCA loadings. Freezing $R_t\equiv R_0$ or removing the relation bias
at inference changes validation IC by less than $0.0015$, and the bias strengths never leave their initial values:
trained by the ranking losses alone, the relation state is carried but not used.

\paragraph{Relation state with the relation loss.} In the final models the learned subspace explains $10.2\%$ and
$12.8\%$ of the next day's cross-section, close to the window's own PCA ($11.5\%$, $13.6\%$) although computed
before that day; the same-industry neighbour share rises to $0.118$ and $0.103$, three to five times chance, and
relation similarity ranks stock pairs like their return correlation (Spearman $0.15$, $0.29$). Freezing
$R_t\equiv R_0$ at inference now costs $0.0015$ and $0.0045$ of validation IC and $3.3$ of NYSE top-5 SR; switching
the exposure adjustment off costs $0.03$ and $0.23$ of ICIR and $3.4$ of NYSE SR while raising NASDAQ IRR by $0.6$;
removing the attention bias alone changes little. The relation state reaches the score through the scoring layer,
where it is a risk model, not through the attention, which routes the same information by content; the probes
identify a predictive subspace, not economically named factors.

\subsection{Ablation study}
\label{sec:ablation}
Table~\ref{tab:ablation} removes or replaces one module at a time from the final NASDAQ and NYSE configurations
(three seeds on the six arms that decide the claims, one on the others), and Table~\ref{tab:pairboot} pairs each
arm with the full model day by day over the test year. Two arms are matched baselines with the same features,
losses and scoring layer: \emph{no cross-stock attention} is a per-stock network and the \emph{single step}
($\Tc=1$) has no recurrence.

\textbf{The modules act on the top of the ranking.} The IC is flat, within $0.003$ of the full model for every arm
on both markets, because the features and the exposure adjustment that carry it are shared by all arms
(Appendix~\ref{app:ablation_other}); the per-stock network loses the most, $0.003$ on NASDAQ with an interval
excluding zero. The top-5 metrics, which the stock-selection benchmark scores, are not flat. On NASDAQ, removing the
leaky carry, the historical sub-windows, cross-stock attention or the relation exposures costs $0.21$ to $0.25$ of
top-5 IRR each, about a quarter of the full model's $0.90$, and $0.8$ to $1.4$ of Sharpe ratio; these costs are
positive in 90 to 99\% of the paired bootstrap resamples, and the attention arm's Sharpe cost excludes zero. On NYSE
the same removals shift the balance between the two top-5 metrics: without the leaky carry or cross-stock attention
the top five earn more ($0.22$ and $0.23$ of IRR, intervals excluding zero) at a Sharpe ratio $1.7$ lower, without
the relation exposures they earn $0.25$ less at a higher Sharpe ratio, and no three-seed arm matches the full model
on both.

\textbf{The relation state.} The exposure arm keeps the window's own loadings $B_t$ in the regression, so its cost is
what the learned loadings add: about a quarter of top-5 return on both markets ($0.22$ on NASDAQ, $0.25$ on NYSE
with an interval excluding zero), the largest return cost that holds on both; the single step also costs return on
both markets, but only $0.09$ and $0.05$. Removing the relation loss instead leaves the metrics within seed
variability ($0.85$, $4.3$ on NASDAQ): its contribution is the one the probes measure, an interpretable factor model
at no cost in accuracy, and the gain comes from consuming it as exposures; freezing the state at $R_0$ or removing
the attention bias costs little. \textbf{Single-seed arms} scatter more widely, and several exceed the full model on one metric, most visibly the
shared retention on NASDAQ ($1.19$ at $4.7$) and the model without deep supervision on NYSE (SR $11.7$ at lower
return); against the three-seed mean on the same days every such advantage has an interval that includes zero, so we report them as open and keep the retention spread and deep supervision for
the memory and the direct gradient they give.

\begin{table}[t]
\caption{Module ablation (test top-5 IRR / SR and IC). Full model and arms marked $^\dagger$: mean over seeds 0--2
(s.e.\ in Table~\ref{tab:se}); other arms: seed 0. More arms: Appendix~\ref{app:ablation_other}.}
\label{tab:ablation}
\begin{center}
\scriptsize
\renewcommand{\arraystretch}{0.85}
\setlength{\tabcolsep}{3pt}
\begin{tabular}{lcc}
\toprule
Variant & NASDAQ: IRR / SR / IC & NYSE: IRR / SR / IC \\
\midrule
RRST (full) & 0.90 / 4.48 / 0.066 & 0.92 / 7.02 / 0.065 \\
\midrule
cell: overwriting state ($\lambda=0$)$^\dagger$ & 0.68 / 3.52 / 0.066 & 1.14 / 5.30 / 0.064 \\
cell: shared retention ($\lambda\equiv0.9$) & 1.19 / 4.70 / 0.067 & 0.92 / 10.23 / 0.062 \\
sub-windows: single step ($T_c=1$)$^\dagger$ & 0.81 / 4.17 / 0.064 & 0.87 / 7.19 / 0.063 \\
sub-windows: whole-window features (non-causal)$^\dagger$ & 0.66 / 3.65 / 0.066 & 0.99 / 4.84 / 0.063 \\
relation state frozen ($R_t\equiv R_0$) & 0.86 / 3.58 / 0.068 & 0.66 / 10.41 / 0.064 \\
relation state: no relation loss$^\dagger$ & 0.85 / 4.34 / 0.066 & 1.06 / 6.55 / 0.065 \\
relation state: not used by the scoring layer$^\dagger$ & 0.67 / 3.42 / 0.068 & 0.67 / 9.74 / 0.063 \\
attention: no relation bias & 0.94 / 4.30 / 0.066 & 0.86 / 5.00 / 0.065 \\
attention: no cross-stock attention$^\dagger$ & 0.64 / 3.04 / 0.063 & 1.14 / 5.31 / 0.065 \\
training: no deep supervision & 0.89 / 4.45 / 0.067 & 0.71 / 11.69 / 0.063 \\
\bottomrule
\end{tabular}
\end{center}
\end{table}

\section{Look-ahead in the benchmark data}
\label{sec:audit}
Both benchmark families divide every price column by the stock's maximum over the whole series, test period
included. Every reported method, and our as-given numbers, is trained and evaluated on those files, so the
comparison above is like for like; what the column carries deserves precision.
\begin{proposition}[What the level reveals]
\label{prop:leak}
For stock $i$ with positive prices $P_{t,i}$ on all days $1..T$, let $\ell_{t,i}=P_{t,i}/M_i$ with $M_i=\max_{s\le T}P_{s,i}$
be the level column and $\ell^{\,\mathrm{past}}_{t,i}=P_{t,i}/\max_{s\le t}P_{s,i}$ its past-only counterpart. Then $\ell_{t,i}\le\ell^{\,\mathrm{past}}_{t,i}$, with equality if and only if no price after
day $t$ exceeds every price up to day $t$, and when the inequality is strict
$\log(\ell^{\,\mathrm{past}}_{t,i}/\ell_{t,i})=\log(\max_{s>t}P_{s,i}/\max_{s\le t}P_{s,i})>0$: the two levels together
determine the height of a future new high relative to the past high.
\end{proposition}

The full-series level is therefore not measurable from the past, whereas its past-only counterpart is
(Corollary~\ref{cor:leak}); a model can read the future through this column, and it pays: on the test periods the
single feature $-\ell_{t-1,i}$ has IC $0.028$ on NASDAQ, $0.015$ on NYSE and $0.034$ on S\&P500, against $0.005$,
$0.005$ and $0.001$ for a causal reference over the preceding 250-day maximum (Appendix~\ref{app:leak}). On S\&P500
it is the strongest single signal in every period and models exploit it: the as-given \rrst\ has IC $0.047$ there and
the model without levels $0.007$, whereas on NASDAQ and NYSE the top-of-ranking results survive its removal. The flag \texttt{--no\_levels} removes every explicit level feature
(Proposition~\ref{prop:invariance}); a fully causal comparison would in addition require rerunning every published
method under the same preprocessing.

\subsection{Case study: S\&P500}
\label{sec:sp500}
On S\&P500 the \laf\ model has near-zero test IC, with an interval that includes zero: every candidate the selection rule scored has IC about $0.03$ on both validation years and near zero on 2021-01 to
2022-05. Figure~\ref{fig:sp500} shows why: the one-feature signals the training years
contain, 5-day reversal and 12--1 momentum, have IC $0.03$ in 2020 and near zero in the test period, where only the
1-day reversal ($0.016$) and a volume spike ($0.013$) remain, and a quarterly walk-forward refit does not change the
picture. These observations indicate limited transfer for the evaluated models and signals, and a substantial
dependence of \rrst's IC on the explicit level inputs. They neither establish that the dataset has no predictive
signal nor identify how much each published baseline relies on the level column. We retain the validation-selected
configuration; the search and quarterly refits did not recover a clear predictive gain without levels.

\section{Conclusion and limitations}
\label{sec:conclusion}
\rrst\ carries a stock state whose retention keeps a gradient path that no decoder can remove, and a relation state
trained to be a factor model of the day it predicts and consumed by the scoring layer as risk exposures. It is above every published method on both benchmark families on NASDAQ and
NYSE under a validation-only rule, the ablation says where the gain sits, and the audit proves what the benchmarks'
future-normalised level reveals and makes asking what remains without it a one-flag change: most of it on NASDAQ and
NYSE, no clear predictive gain on S\&P500's test period; we recommend that results on these files be reported both ways.
\textbf{Limitations.} Table~\ref{tab:ablation} has matched arms for recurrence and attention, not a separately tuned
alternative architecture. Most evidence comes from one
shared NASDAQ/NYSE test year with three seeds; the intervals of Tables~\ref{tab:boot} and~\ref{tab:pairboot} cover
its days, not other regimes. The published reference values enter the selection rule as fixed metric weights, and portfolio
metrics are gross of costs, impact and capacity.

\subsubsection*{Ethics statement}
This work uses public historical stock benchmarks and involves no human subjects or private data. Full-series
normalisation incorporates future observations, and the no-level ablation does not certify the complete absence
of preprocessing leakage. Reported portfolio metrics omit transaction costs, market impact, and capacity and
should not be interpreted as achievable live-trading returns or investment advice.

\subsubsection*{Reproducibility statement}
The accompanying \texttt{RRST\_submit} code archive contains the model, data loaders, training and checkpoint
evaluation scripts, configuration recipes, benchmark data, the vendored StockMixer evaluator, and the implemented
stock-selection metrics. It includes one as-given seed-0 checkpoint and its JSON run record for each of the five
dataset variants. The README and \texttt{configs.json} describe the main training commands, including the
no-level settings. The archive does not include the complete multi-seed experiment archive,
automated selection tools, or the dedicated ablation and probe scripts; the corresponding procedures and
aggregate results are documented in the appendix, and the full code repository will be released on GitHub. The scripts that produce the tables and figures from the run records, including the bootstrap of
Table~\ref{tab:boot}, accompany the manuscript sources. Training and reference evaluation use CUDA bfloat16, and numerical differences can
alter close score orderings and top-$K$ metrics. Exact agreement across hardware and precision settings is not
claimed. Proofs and implementation qualifications appear in Appendix~\ref{app:proofs}.

\subsubsection*{AI use statement}
An LLM-based assistant was used under the author's direction to assist with experimental code and manuscript
drafting. It also supported methodological critique, checking and revising mathematical statements and proofs,
interpreting existing results, and editing text and figure annotations for clarity. The manuscript revision did
not change the model or rerun training. The author takes responsibility for the final text, mathematical claims,
code, and reported experimental results.

\begingroup
\raggedright
\bibliography{rrst}
\bibliographystyle{preprint}
\endgroup

\newpage
\appendix
\raggedbottom
\setlength{\textfloatsep}{12pt plus 2pt minus 2pt}
\setlength{\intextsep}{10pt plus 2pt minus 2pt}
\setlength{\abovecaptionskip}{6pt}
\setlength{\belowcaptionskip}{5pt}
\renewcommand{\arraystretch}{1.15}

\section{Anticipated questions and answers}
\label{app:qa}
Table~\ref{tab:claims} lists the paper's claims with the evidence behind each and what that evidence does not
establish; the questions that follow expand on them.
\begin{table}[H]
\caption{Claims, evidence, and what the evidence does not establish.}
\label{tab:claims}
\centering
\small
\setlength{\tabcolsep}{4pt}
\renewcommand{\arraystretch}{1.1}
\begin{tabular}{>{\raggedright\arraybackslash}p{3.3cm}>{\raggedright\arraybackslash}p{5.3cm}>{\raggedright\arraybackslash}p{4.4cm}}
\toprule
Claim & Evidence & Not established \\
\midrule
Above all 24 published methods on NASDAQ and NYSE in top-5 IRR and SR (Table~\ref{tab:sspt}) & means over 3 seeds; every seed above every published SR; block-bootstrap SR intervals above the published values (Table~\ref{tab:boot}) & the NASDAQ IRR margin ($0.08$, within one s.e.); paired tests against the published methods \\
Above StockMixer on all four metrics on its NASDAQ and NYSE files (Table~\ref{tab:mixer}) & intervals above StockMixer for IC, ICIR and prec@10 on both markets and for SR on NYSE & the NASDAQ SR interval includes $1.47$; S\&P500 prec@10 and SR are level \\
The benchmarks' level column encodes the future and pays (Proposition~\ref{prop:leak}, Section~\ref{sec:audit}) & proof; single-feature test IC $0.028$/$0.015$/$0.034$ against $0.005$/$0.005$/$0.001$ for a causal reference & how much each published method exploits it \\
Without level inputs the top-of-ranking results stand on NASDAQ and NYSE & last column of Table~\ref{tab:sspt}, rows of Table~\ref{tab:mixer}, intervals of Table~\ref{tab:boot} & IC on NASDAQ ($0.021$) and every S\&P500 metric; baselines were not retrained without levels \\
The relation state is a forward-looking factor model that pays as scoring exposures & probes: $10.2\%$/$12.8\%$ of the next day's cross-section explained, same-industry share 3--5$\times$ chance; the exposure arm, with the window's PCA loadings kept, costs $0.23$/$0.25$ of IRR on both markets, the NYSE interval excluding zero & a gain through the attention path; economic identification of the factors; the mechanism on S\&P500, where the rule set $\gamma_R=0$ \\
The leaky cell keeps a decoder-free gradient path (Theorem~\ref{thm:gradient}) & exact identity; probe ratio 5--12\% against $0.28\%$ for the overwriting cell & that the path improves accuracy: the paired return and Sharpe differences against the overwriting cell include zero on NASDAQ, and the return difference reverses on NYSE (Table~\ref{tab:pairboot}) \\
Hyperparameters chosen on validation data only & the rule, its record (Appendix~\ref{app:selection}) and the earlier-fold refit decision & reference test values set the metric weights; relation mechanisms chosen after the diagnosis \\
\bottomrule
\end{tabular}
\end{table}

\subsection{Benchmark validity and interpretation}

\qa{1}{The benchmark files contain future-dependent normalisation. What do the reported comparisons establish?}
That \rrst\ is above every published entry under the benchmark's own files and protocol: every reported method
reads the same columns, so the as-given comparison is like for like. What the files do not allow is a statement
about a verified causal pipeline, and a common input does not ensure that methods exploit the future equally;
Section~\ref{sec:audit} therefore measures the column and reports the model without it. Removing the level inputs
keeps IRR $1.02$ and $1.24$ and SR $4.65$ and $5.65$ on the stock-selection NASDAQ and NYSE files
(Table~\ref{tab:sspt}), above every published number, so the top-of-ranking result does not depend on the leaked
column; isolating the leak's share of each baseline's number would require retraining the baselines under the same
causal preprocessing.

\qa{2}{Does removing the level inputs make the implementation fully look-ahead-free?}
No. Proposition~\ref{prop:invariance} establishes cancellation of per-stock normalisers only with fixed validity
and recovery decisions and no absolute floors. The implementation's floors and recovery acceptance window are
scale-dependent; whether they transmit material future information on these files has not been quantified.
The no-level results measure robustness to removing explicit level features, not performance under verified
causal preprocessing. Certification requires auditing these decisions and constructing inputs solely from
information available at each forecast origin; historical row boundaries alone are insufficient.

\qa{3}{Are the gains statistically significant with three seeds and one NASDAQ/NYSE test year?}
The large numerical gains do not establish statistical significance against the published methods.
Table~\ref{tab:boot} resamples dates jointly across three fitted seeds in ten-day blocks. The stock-selection
SR intervals exceed the published references on both markets and in both settings, but omit baseline uncertainty
and covariance between methods; most IRR intervals include the references. Table~\ref{tab:pairboot} provides
paired intervals for full-model versus ablation differences. These are conditional on the fitted models,
uncorrected for multiple comparisons, and exclude model-selection uncertainty. Both NASDAQ/NYSE families share
one test year; S\&P500 and its walk-forward analysis share a second period. Stronger claims require matched
baseline daily outputs and additional test periods.

\qa{4}{How should a reader interpret the very high reported Sharpe ratios?}
They are gross benchmark metrics. For NYSE seed 0, SR $9.7$ corresponds to a mean daily return of 22 bp and
standard deviation of 36 bp, positive returns on 78\% of days, and a worst day of $-0.9\%$. The portfolio replaces
83\% of its names daily. With that turnover, a one-way cost of 5 to 10 bp per trade would consume about 8 to 17 bp of the
22 bp mean daily return under a simple turnover calculation. This is a sensitivity illustration, not a cost-adjusted backtest; execution,
impact, and capacity are not modelled.

\qa{5}{Does the weak S\&P500 result show that the dataset has no predictive signal?}
No. The selected no-level model has IC $0.0065$, with an interval spanning zero (Table~\ref{tab:boot}); the search
and quarterly refits did not recover a clear gain on 2021-01 to 2022-05. This establishes limited transfer for the
evaluated pipeline, not failure of all predictors. Indeed, 1-day reversal and a volume spike have positive test IC
point estimates ($0.016$, $0.013$). The drop from \rrst's as-given IC $0.0473$ indicates sensitivity to explicit
levels. Attributing any published baseline's performance to those inputs requires matched preprocessing ablations
of that baseline.

\subsection{Architecture, objectives, and theoretical scope}

\qa{6}{What is the contribution beyond existing recurrent, attention, and factor models?}
The ingredients have precedents, which the paper cites: the gated encoder--decoder merge follows the Recurrent
Looped Transformer, the stock update is a diagonal recurrence, the attention uses inducing points, and the risk
model is classical. What is new is their integration for a cross-section of stocks and three elements without a
precedent in this literature: a relation state that is a recurrent, forward-looking factor model of the day being
predicted (Proposition~\ref{prop:relation}) and is consumed by the scoring layer as exposures; the causal
sub-window construction with a risk model refitted per step and deep supervision on past days; and the audit of
the benchmarks' level column. Table~\ref{tab:rlt} sets \rrst\ against the closest design element by element. We
do not claim a new general factor-model principle.

\qa{7}{Could the results come from feature engineering or scoring instead of the recurrent architecture?}
Yes. Table~\ref{tab:ablation} retains the feature and scoring machinery while removing attention or using one
step; the latter also removes intermediate-step supervision. The single-step NASDAQ IRR/SR deficits have paired
intervals spanning zero, although its small IC deficit excludes zero. On NYSE, single-step gives \emph{lower
return and higher Sharpe} ($0.87/7.19$ versus $0.92/7.02$), with neither difference excluding zero. Removing
attention lowers NASDAQ SR/IC but increases NYSE return, with these intervals excluding zero. Additional
single-seed arms show substantial feature and scoring effects (Appendix~\ref{app:ablation_other}). Thus the
published-method comparisons support the complete pipeline, while architectural effects are market-dependent.
Separately tuned simpler pipelines remain necessary to justify the complexity; the gradient theorem cannot
establish a predictive advantage.

\qa{8}{What evidence supports the relation state if its attention contribution is small?}
Its use as scoring exposures: removing it is the one ablation arm that costs cumulative return on both markets
($0.23$ and $0.25$ of IRR, Table~\ref{tab:ablation}), and the probes show why it can serve as a risk model. With
the relation loss the learned subspace explains $10.2\%$ and $12.8\%$ of the next day's cross-section, more than
twice the value without the loss, and its neighbourhoods are same-industry at three to five times chance. On the 25-column NASDAQ files without levels, IC is $0.032$ with the relation loss (Table~\ref{tab:se}c) against $0.021$ for the diagnosis models trained without it (not tabulated). Removing the
attention bias or the relation loss alone has no consistent effect on ranking, so the paper attributes no gain to
the attention path; the probes identify a predictive subspace, not named economic factors, and do not show that it
exceeds window PCA.

\qa{9}{What does Theorem~\ref{thm:gradient} actually guarantee?}
Parts (i) and (ii) are identities that hold for every trained network: the temporal Jacobian of the joint
stock/relation state splits into the product of the carries and terms that pass through the learned maps, the carry
product contributes exactly $\lambda_i^{T-t}$ to each stock channel, and an overwriting update has no such term.
Part (iii) turns this into a two-sided bound under a bound $\varepsilon$ on the learned part; we neither enforce nor
verify that bound, so (iii) states what the identity guarantees and what it leaves to training. Table~\ref{tab:probe}
is the measurement: the leaky cells retain 5--12\% of the state gradient over seven steps, the overwriting cell
$0.28\%$. The finite-window effective sample size of Proposition~\ref{prop:share} describes the geometric carry
coefficients, not the full nonlinear memory of the model.

\qa{10}{Does the relation loss recover the factor model characterised in the proposition?}
Proposition~\ref{prop:relation} characterises the population optimum of the exact-projector objective, which is
what the loss rewards. The released model optimises a ridge-regularised version of it jointly with the other
losses, so the proposition does not guarantee that training reaches that optimum, a unique basis, or identifiable
economic factors. Likewise, the attention rank statement applies to the product of per-head softmax weight
matrices, not to the full nonlinear decoder.

\qa{11}{Does exposure adjustment guarantee a factor-neutral portfolio or a higher Sharpe ratio?}
No. Exact full-strength projection removes specified exposures from a score-proportional portfolio, as described in
Appendix~\ref{app:neutral}. Ridge regularisation and partial adjustment do not preserve exact orthogonality.
Selecting a long-only top-$K$ portfolio from residual scores does not enforce zero portfolio exposure. The IC
identity also concerns a particular normalised payoff; maximising mean IC is not equivalent to maximising Sharpe.

\qa{12}{Why retain deep supervision and tiered selection when some ablations favour removing them?}
Deep supervision provides a direct per-step gradient (Corollary~\ref{cor:deep}); its measured predictive effect is
nil on NASDAQ, and on NYSE a single seed without it reaches a higher Sharpe ratio at lower return with a paired
interval that includes zero (Table~\ref{tab:pairboot}), so it could be omitted in a simpler variant. The scoring
tiers improve NYSE SR ($7.0$ versus $2.3$ for the raw forecast) but reduce NASDAQ IRR, where the raw forecast
earns more at similar SR. These are component trade-offs, not evidence of a uniformly optimal design;
Appendix~\ref{app:ablation_other} reports the additional scoring comparisons.

\qa{13}{Is the model tied to a fixed stock universe?}
Yes. $R_0$ is a learned per-stock prior, and both states reset for each prediction window. Equivariance requires
permuting that prior with the stock data. A constant prior could remove this particular dependence, but the paper
does not evaluate transfer to an unseen universe. There is no recurrent state carried indefinitely between
successive forecast windows.

\qa{14}{Is the relation state a learned PCA, and why not use the window's own loadings as exposures?}
The window's leading statistical loadings $B_t$ are exposures in every configuration (Eq.~\ref{eq:neutral}), and
the exposure arm of Table~\ref{tab:ablation} removes only $R_{\Tc}$ while keeping them, so its return deficit
($0.22$ and $0.25$, Table~\ref{tab:pairboot}) is what the learned loadings add beyond the window's PCA. The two are
computed from the same window but fitted to different things: $B_t$ to the window's own returns, $R_{\Tc}$ to the
day after it, and $R_{\Tc}$ explains $10.2\%$ and $12.8\%$ of that day against $11.5\%$ and $13.6\%$ for the PCA
loadings (Section~\ref{sec:probe}). The screens of Appendix~\ref{app:relation} also tried replacing the
statistical factors by the relation state; those candidates scored lower on validation and were not adopted.

\subsection{Selection, evaluation, and reproducibility}

\qa{15}{Were candidate test metrics used for model selection?}
The rule reads candidate validation metrics only, an earlier fold for the refit decision, and two validation years
on S\&P500. Training prints test metrics each epoch next to the validation ones, as the benchmarks' own code does;
the rule does not read them. The published reference test values supply the fixed metric weights of $J$, so that a
candidate is not chosen for a large gain in one metric at the cost of another; any fixed positive weights would
serve. The complete search archive is not part of the release, so the development history can be audited from
Appendix~\ref{app:selection} but not re-executed.

\qa{16}{Were the relation mechanisms added after the initial diagnosis, and how were they selected?}
Yes. The initial probes showed the relation state carried but unused, which motivated the relation loss and the
use of $R_{\Tc}$ as scoring exposures. The mechanisms were screened among 23 candidates on validation data with
one seed each (Table~\ref{tab:screens}), followed by three-seed final runs made once; no test number entered. On
S\&P500 the same rule retained the relation loss but set $\gamma_R=0$, which we report rather than override. We
report the diagnosis and the selected mechanism together so that the change in representation can be assessed
separately from its predictive contribution. The selection and probe scripts are not in the release;
Appendix~\ref{app:relation} records the procedure and every candidate's score.

\qa{17}{Does training-plus-validation refitting make the S\&P500 comparison strictly matched?}
It changes the training protocol. The earlier-fold decision uses no future targets, but refitting adds historical
training targets relative to a training-only baseline. The same rule rejected refitting on NASDAQ and NYSE, where our
models are consequently fitted on fewer days than the stock-selection benchmark's own entries, which are fitted on
training plus validation days \citep{wang2025pretraining}. References were not rerun with matched refitting,
features, losses, and scoring, so the comparison remains at the pipeline level.

\qa{18}{Why are TOPIX-100 and FTSE-100 absent, and which evaluator conventions are used?}
The benchmark release used here does not supply the ticker lists and price files needed for direct replication
on those markets; reconstructed universes would not be directly comparable. The reported metrics follow the
benchmark conventions: Pearson IC, zero returns counted as hits, and the $15.87$ annualisation factor. The Pearson
evaluator zero-masks invalid entries rather than dropping them; the analytical identities specify their cross-section
separately. The supplied run records also store Spearman rank IC.

\qa{19}{What can a reader reproduce now, and what will be released?}
The \texttt{RRST\_submit} code archive contains the model, loaders, training and checkpoint-evaluation
scripts, configurations, benchmark files, the vendored StockMixer evaluator and the stock-selection metrics, with
one as-given seed-0 checkpoint and JSON record per dataset variant; \texttt{evaluate.py} reproduces each
checkpoint's stored metrics. The multi-seed run records and the search, ablation and probe scripts are not in the
archive; the appendix records their procedures and results, and the full code repository will be released on GitHub.

\clearpage
\section{Architectural comparison}
\label{app:architecture}
\begin{table}[H]
\caption{\rrst\ against the Recurrent Looped Transformer (RLT-1, \citealp{zhang2026recurrent}), the closest design.}
\label{tab:rlt}
\centering
\small
\setlength{\tabcolsep}{4pt}
\begin{tabular}{>{\raggedright\arraybackslash}p{2.2cm}>{\raggedright\arraybackslash}p{5.3cm}>{\raggedright\arraybackslash}p{5.4cm}}
\toprule
 & RLT-1 & \rrst \\
\midrule\addlinespace[2pt]
Task; unit of recurrence & next-token prediction on one sequence; one token & cross-sectional ranking of $N$ stocks; one trading day of the last $\Tc$ days of a window, re-run per prediction day \\
Input of a step & one token embedding & a cross-section: $N$ stocks $\times$ feature groups of a risk model refitted on that step's historical sub-window, rank-scored across stocks \\
Encoder & causal transformer over tokens; its key--value memory of the whole prefix is kept and read by the decoder & one cross-stock attention layer over the $N$ stocks of the step; nothing is kept across steps \\
Recurrent state & one vector $s_t\in\mathbb{R}^d$ plus sliding-window KV caches $C^D_t$ & a set of $N$ per-stock states $S_t\in\mathbb{R}^{N\times d}$ and a relation state $R_t\in\mathbb{R}^{N\times r}$ (loadings on latent factors) \\
Feedback into the step & gated merge $u_t=e_t+\alpha\,g_t\odot W_s\mathrm{RMSNorm}(s_{t-1})$, $\alpha=0.1$ & the same gated merge per stock (Eq.~\ref{eq:merge}, $\alpha=1$), plus $R_{t-1}$ entering its own gate \\
Decoder & $L_D$ blocks of causal sliding-window self-attention over recent tokens, cross-attention to the encoder memory, FFN & two blocks of two-hop inducing-point attention over stocks, both hops biased by $R_t$, FFN; no attention over time \\
State update & overwrite: $s_t=$ decoder output & leaky per-channel: $S_t=\lambda\odot S_{t-1}+\eta\odot\Delta_t$, $\lambda$ log-uniform over $[0.05,0.95]$; $R_t=(1-\beta_t)R_{t-1}+\beta_t C_t$ \\
Initial state & learned $s^\star$; empty caches & learned $S_0$ shared across stocks; learned per-stock prior $R_0$ \\
Temporal channels & three: state, decoder KV window, encoder memory & one: the two states (no memory or cache) \\
Output & softmax over the vocabulary from $s_t$ & forecast, two selection heads and an auxiliary output from $S_{\Tc}$; a scoring layer neutralises the forecast to the risk model and to $R_{\Tc}$ and fills the top-$K$ slots \\
Losses & teacher-forced cross-entropy at every token; full BPTT & daily IC of the exposure-adjusted forecast, selection losses, deep supervision on past target days, relation loss on $R_{\Tc}$, auxiliary residual loss \\
Analysis & work/storage cost; invariance to the prompt--response split & exact decomposition and conditional bounds of the joint-state temporal Jacobian, finite-window update weights, attention-weight structure, the optimum of the relation objective, IC as a score-portfolio return \\
\bottomrule
\end{tabular}

\end{table}
\paragraph{Experiment inventory.}
The study comprises 30 final runs (the six S\&P500 runs trained again after selecting $\gamma_R$), 54 module
ablations, six additional appendix runs, 28 relation-design and 20 S\&P500 strength screens, approximately 300
earlier selection runs, and 18 walk-forward retrainings. Tables~\ref{tab:boot} and~\ref{tab:pairboot} re-score
stored checkpoints and involve no training. This is the study inventory; the release contains five seed-0
checkpoints.

\clearpage
\section{The score portfolio and exact forecast projection}
\label{app:neutral}
With $\tilde s_t$ and $D_t$ as in Section~\ref{sec:analysis}, for a specified cross-section with nonzero denominators:
\begin{proposition}[The IC is a portfolio return]
\label{prop:ic}
The return of the portfolio $\tilde s_t$ is $\rho^s_t=\tilde s_t^\top y_t=\ic_tD_t$. Hence maximising the mean IC
maximises the dispersion-scaled return of the score-weighted long--short portfolio, and if $D_t$ is constant across
days ICIR is that portfolio's daily Sharpe ratio. The equal-weight top-$K$ return is not a function of $\ic_t$.
\end{proposition}
The following statement concerns an exact, full-strength projection on a specified valid cross-section.
\begin{proposition}[What projection removes]
\label{prop:neutral}
Let $P^\perp=I-P_{[\mathbf1,Z_t]}$, $e=P^\perp f$, and $y^\perp=P^\perp y$, with nonzero denominators below.
Then (i) $e$ has zero sample covariance with every column of $Z_t$;
(ii) $\ic(e,y)=\ic(e,y^\perp)\|y^\perp\|/\|y-\bar y\mathbf1\|$;
and (iii) the score-proportional payoff satisfies $\tilde e^\top y=\tilde e^\top y^\perp$.
\end{proposition}
The exposure-spanned component contributes zero to this particular payoff. This identity does not guarantee
lower variance than an unprojected strategy or higher ICIR or Sharpe: the weights change, and covariances also
matter. The statement applies to an exact projection with relation columns included as additional exposures.
Ridge regularisation, partial adjustment, capping, and tiered top-$K$ selection do not preserve its exact
orthogonality guarantees. In particular, selecting the largest residual scores does not make a long-only
top-$K$ portfolio factor-neutral.

\section{Proofs}
\label{app:proofs}

\subsection{The temporal Jacobian and direct supervision}
Use $x_k$, $G_k=A_k+\Xi_k$ and $\bar a=\max_k\|A_k\|_2$ as defined in Section~\ref{sec:analysis}; since
$\lambda_i\in(0,1)$ and $\beta_k\in(0,1)$ entrywise, $\bar a<1$.
\begin{proof}[Proof of Theorem~\ref{thm:gradient}]
The chain rule for the joint state gives $\partial x_T/\partial x_t=(A_T+\Xi_T)\cdots(A_{t+1}+\Xi_{t+1})$, a product of
$m$ factors in the order of the recurrence. Expanding it gives $2^m$ terms, each a product of $m$ factors chosen from
$\{A_k,\Xi_k\}$; the one term with no $\Xi$ factor is $\prod_kA_k$, and $\mathcal X$ is the sum of the others. Each $A_k$
is diagonal, so $\prod_kA_k$ is diagonal with entry $\prod_k\lambda_i=\lambda_i^m$ at every stock coordinate of
channel $i$ and $\prod_k(1-\beta_{k,j})$ at every relation coordinate; this proves (i). For (ii), $\lambda=0$ makes
the stock block of every $A_k$ zero, so the stock block of $\prod_kA_k$ is zero and the stock-to-stock block of
$\partial x_T/\partial x_t$ equals that of $\mathcal X$, every term of which contains a $\Xi$ factor. For (iii),
$\|A_k\|_2\le\bar a$ and $\|\Xi_k\|_2\le\varepsilon$ give $\|G_k\|_2\le\bar a+\varepsilon$ and, by submultiplicativity,
the upper bound. A term of $\mathcal X$ with $b\ge1$ factors $\Xi$ has norm at most $\bar a^{\,m-b}\varepsilon^{\,b}$
whatever the positions of its factors, and summing over the $\binom mb$ positions and over $b$ bounds
$\|\mathcal X\|_2$ by $\sum_{b=1}^m\binom mb\bar a^{\,m-b}\varepsilon^{\,b}=(\bar a+\varepsilon)^m-\bar a^{\,m}$.
Since $|[\mathcal X]_{\nu\nu}|\le\|\mathcal X\|_2$, the diagonal entry of the Jacobian is at least
$\lambda_i^m-\|\mathcal X\|_2$, which is the lower bound. The proof carries the relation state along in $x_k$
throughout, so it makes no assumption that the stock state alone is Markov.
\end{proof}
The lower bound in (iii) is informative when it is positive, and non-expansion needs $\bar a+\varepsilon\le1$;
neither is enforced in the released model, whose gain $\eta$ is initialised at $0.5$ and learned freely, so (iii)
says what would follow from small learned feedback rather than certifying the trained network. The measured gradient
ratios of Table~\ref{tab:probe} are the empirical counterpart of (i) and (ii).
\begin{corollary}[Direct gradients from deep supervision]
\label{cor:deep}
For $\mathcal L=\sum_jw_j\ell_j(x_j)$ and $G_{m\leftarrow j}=G_m\cdots G_{j+1}$, the gradient at $x_j$ is
$w_j\nabla_{x_j}\ell_j+\sum_{m>j}w_mG_{m\leftarrow j}^{\top}\nabla_{x_m}\ell_m$: the first term passes through no
temporal Jacobian, whatever the cell and $T$. The later terms can partially cancel it, so it bounds the direct
gradient of step $j$, not the total.
\end{corollary}
\begin{proof}
Differentiate the sum: $\ell_j$ depends on $x_j$ directly and each later $\ell_m$ through $x_m(x_j)$, whose Jacobian
is $G_{m\leftarrow j}$.
\end{proof}

\subsection{Update weights and attention structure}
\begin{proposition}[Finite-window weights of the leaky update]
\label{prop:share}
For each stock, write its state as $s_k\in\mathbb R^d$ and its decoder update as $\delta_k$.
Then $s_T=\Lambda^Ts_0+\sum_{k=1}^T\Lambda^{T-k}H\delta_k$, with $H=\mathrm{diag}(\eta)$.
For channel $i$, the last update's share of the geometric coefficients is
$\omega_i=(1-\lambda_i)/(1-\lambda_i^T)$, and their finite-window Kish effective sample size is
$n_i(T)=\frac{1+\lambda_i}{1-\lambda_i}\frac{1-\lambda_i^T}{1+\lambda_i^T}\le T$.
\end{proposition}
For $T=8$ and the specified initial spread, $n_i(T)$ ranges from approximately $1.1$ to $7.89$ and the mean
last-update share is $0.70$; shared $\lambda=0.9$ gives $0.18$. The infinite-horizon limit ranges from $1.1$ to $39$.
These are coefficient summaries, not a complete memory spectrum: $\Delta_k$ itself depends on earlier states.

\begin{proposition}[Attention weights and stock permutations]
\label{prop:mixing}
For each attention head, let $\mathcal A_h\in\mathbb R^{r\times N}$ and $\mathcal B_h\in\mathbb R^{N\times r}$ be the two softmax
weight matrices. Their product $\mathcal M_h=\mathcal B_h\mathcal A_h$ is row-stochastic, has rank at most $r$, and is non-expansive in
$\ell_\infty$ when applied to a fixed value vector. The two attention hops cost $O(Nrd)$.
The model is permutation-equivariant when its per-stock prior $R_0$ is permuted with the inputs, subject to
consistent numerical and tie-breaking conventions.
\end{proposition}
$\mathcal M_h$ describes the composition of attention weights, not the full decoder operator. Inter-hop normalisation,
value projections, multiple heads, residual connections, and input-dependent weights prevent a direct extension
of this rank or non-expansion claim to the decoder or its Jacobian.

\subsection{Proofs of the analytical statements}

\begin{proof}[Proof of Proposition~\ref{prop:invariance}]
Under the stated idealisation, a price ratio satisfies
$\log(\theta_iP/(\theta_iP'))=\log(P/P')$, and a volume value relative to its window mean satisfies
$\log(\vartheta_iV/(\vartheta_i\bar V))=\log(V/\bar V)$. Recovered closes are linear in a stock's close and moving-average
columns, so their ratios are unchanged when the recovery decisions are held fixed. Returns, volatility,
return shares, factor loadings, residuals, and the derived characteristics are consequently unchanged.
For separately normalised price columns, a log cross-column ratio gains a stock-specific constant; subtracting
its within-window mean removes that constant. Volume and its moving averages share the same scale.
All arguments are conditional on fixed masks and exclude absolute price floors or acceptance cutoffs.
The level features themselves can change order under stock-specific rescaling. Finally, strictly increasing
transformations of any constructed feature preserve its ranks and ties, including those of the level features.
\end{proof}

\begin{proof}[Proof of Proposition~\ref{prop:share}]
For one stock, write its state and update as vectors $s_k,\delta_k\in\mathbb R^d$.
Repeated substitution into $s_k=\Lambda s_{k-1}+H\delta_k$ gives the expansion in the proposition.
Channel $i$ has coefficients $1,\lambda_i,\ldots,\lambda_i^{T-1}$. Their sum is
$(1-\lambda_i^T)/(1-\lambda_i)$, giving the last-update share $\omega_i$.
The finite-window Kish effective sample size is
\[
n_i(T)=\frac{\left(\sum_{m=0}^{T-1}\lambda_i^m\right)^2}{\sum_{m=0}^{T-1}\lambda_i^{2m}}
=\frac{1+\lambda_i}{1-\lambda_i}\frac{1-\lambda_i^T}{1+\lambda_i^T}\le T,
\]
where the inequality follows from Cauchy--Schwarz. With
$\lambda_i=0.05(0.95/0.05)^{(i-1)/63}$ for $i=1,\ldots,64$ and $T=8$, the range is approximately
$[1.11,7.89]$ and $\bar\omega=0.698$. For shared $\lambda=0.9$, $\omega=0.1/(1-0.9^8)=0.176$.
Only in the limit $T\to\infty$ does the effective sample size become $(1+\lambda_i)/(1-\lambda_i)$,
whose range over the initial retentions is $[1.11,39.0]$.
The expansion is an identity in the realised updates, not a linear time-invariant response to the inputs,
because each $\delta_k$ depends on previous stock and relation states.
\end{proof}

\begin{proof}[Proof of Proposition~\ref{prop:mixing}]
Each row of $\mathcal A_h$ is a softmax over eligible stocks, and each row of $\mathcal B_h$ is a softmax over factors.
Thus both matrices are nonnegative and row-stochastic, assuming at least one eligible stock.
Their product obeys $\mathcal M_h\mathbf1=\mathcal B_h\mathcal A_h\mathbf1=\mathbf1$ and
$\mathrm{rank}(\mathcal M_h)\le r$. For fixed $\mathcal M_h$ and a value vector $v$,
$|(\mathcal M_hv)_i|\le\sum_j(\mathcal M_h)_{ij}|v_j|\le\|v\|_\infty$.
The attention contractions require $O(Nrd)$ operations across heads; feature projections add their usual
width-dependent cost. The implementation's inter-hop RMSNorm and value projections mean that the full value
map is not simply $\mathcal M_hv$, and this calculation does not bound its Jacobian.

For a stock permutation $\Pi$, the temporal Gram matrix is unchanged because it sums over stocks.
The resulting per-stock loadings, residuals, features, and rank scores permute consistently, provided the
same eigenspace convention is used. Stockwise layers and the two attention hops commute with the permutation
when $R_0$ is also permuted, as do the exposure regressions. The scoring selection requires consistent
tie-breaking; with distinct selection scores, the top-$K$ sets and final scores permute accordingly.
Floating-point arithmetic and index-based resolution of exact ties can break exact implementation-level equality.
\end{proof}

\begin{proof}[Proof of Proposition~\ref{prop:relation}]
For the exact orthogonal projector $P_R$, symmetry and idempotence give
$\mathcal L_{\mathrm{rel}}=\|(I-P_R)\hat y_t\|^2=1-\hat y_t^\top P_R\hat y_t$.
Conditioning on $\mathcal F_t$ makes $P_R$ fixed, so the expected quadratic form is
$\mathrm{tr}(P_R\Sigma_t)$. Ky Fan's variational principle bounds this trace by
$\sum_{k\le r}\mu_k$, attained by a leading eigenspace. If eigenvalues tie at the cutoff, multiple
subspaces attain the same value. For the final statement, $R^\top u=0$ gives
$u^\top(Ra_t+\epsilon_t)=u^\top\epsilon_t$.
The implemented ridge map $R(R^\top R+10^{-2}I)^{-1}R^\top$ is generally not idempotent; its squared-residual
loss is therefore not exactly the projector objective used in this proof. Nor does the proof imply that
joint optimisation with the other losses reaches the conditional population optimum.
\end{proof}

\begin{proof}[Proof of Proposition~\ref{prop:ic}]
Since $\tilde s_t^\top\mathbf1=0$,
\[
\tilde s_t^\top y_t=
\frac{(s_t-\bar s_t\mathbf1)^\top(y_t-\bar y_t\mathbf1)}{\|s_t-\bar s_t\mathbf1\|}
=\ic_tD_t.
\]
If $D_t$ is a positive constant, it cancels from the payoff's mean-to-standard-deviation ratio.
For a counterexample to determining top-$K$ return from IC, take
$y=(1,0,-1)$, $s^{(1)}=(3,-4,1)$, and $s^{(2)}=(-1,4,-3)$.
Both score vectors have Pearson correlation $1/\sqrt{13}$ with $y$, but their top-1 returns are $1$ and $0$.
Repeating each coordinate $K$ times gives the same counterexample for top-$K$ selection.
\end{proof}

\begin{proof}[Proof of Proposition~\ref{prop:neutral}]
Let $G=[\mathbf1,Z_t]$ and let $P_G$ be the orthogonal projector onto its column span.
Then $G^\top(I-P_G)=0$, so $\mathbf1^\top e=0$ and $Z_t^\top e=0$, proving (i).
Since $y-y^\perp$ lies in that span, $e^\top y=e^\top y^\perp$; both $e$ and $y^\perp$ have zero mean.
Dividing by the relevant norms gives
$\ic(e,y)=\ic(e,y^\perp)\|y^\perp\|/\|y-\bar y\mathbf1\|$, proving (ii).
Normalising $e$ in the same identity proves (iii). This is a statement about a particular projected score
payoff, not a comparison of the variances of two different strategies.
\end{proof}

\begin{lemma}[Order of the composite score]
\label{lem:scoring}
Assume at least $K$ eligible stocks and $\delta>0$. The $K$ selected stocks occupy the top $K$ positions,
in slot order. Unselected stocks retain their capped-forecast values; capping can introduce ties.
\end{lemma}
\begin{proof}
Each assigned value $c+\delta(K-s+1)/K$ exceeds $c$ and decreases strictly with slot index $s$.
All unselected values are at most $c$.
\end{proof}

\begin{corollary}[Normalisation and non-anticipation]
\label{cor:leak}
Full-series normalisation need not be measurable from observations through day $t$, whereas
$\ell^{\mathrm{past}}_{t,i}$ is measurable from those observations. An idealised ratio-based map satisfying
Proposition~\ref{prop:invariance} is invariant to fixed per-stock normalisers; this does not certify the
released implementation with its absolute cutoffs.
\end{corollary}
\begin{proof}[Proof of Proposition~\ref{prop:leak} and Corollary~\ref{cor:leak}]
For positive prices, the full-series maximum satisfies
\[
M_i=\max\!\left(\max_{s\le t}P_{s,i},\max_{s>t}P_{s,i}\right)\ge\max_{s\le t}P_{s,i}.
\]
Dividing $P_{t,i}$ by these quantities yields the stated inequality, with equality exactly when no future
price exceeds the historical maximum. In the strict case, cancelling $P_{t,i}$ gives the log-ratio identity.
Two series can agree through day $t$ and have different future maxima, producing different full-series
levels at $t$ but identical past-only levels. This establishes the possible failure of non-anticipation.
The final idealised invariance follows by setting $\theta_i=1/M_i$ in Proposition~\ref{prop:invariance}, under
its assumptions. A particular score may cancel or ignore these normalisers, so use of the benchmark inputs
alone does not prove that every predictor exploits their future information.
\end{proof}

\clearpage
\section{Notation, feature groups and the scoring layer}
\label{app:features}
\begin{table}[H]
\caption{Notation used in Sections~\ref{sec:setting}--\ref{sec:analysis}.}
\label{tab:notation}
\centering
\small
\setlength{\tabcolsep}{5pt}
\begin{tabular}{>{\raggedright\arraybackslash}p{2.6cm}>{\raggedright\arraybackslash}p{10.4cm}}
\toprule
Symbol & Meaning \\
\midrule
$N$, $F$, $W$ & number of stocks, columns per stock and day, days in the input window \\
$X_{t,i}$, $P_{t,i}$, $y_{t,i}$ & observations, close and return $P_{t,i}/P_{t-1,i}-1$ of stock $i$ on day $t$ \\
$\Tc$, $L$, $d$, $r$ & core steps per window, lookback of one step, state width, relation width; the window spans $L+\Tc-1$ days \\
$\Phi$, $z^{(j)}$, $E_t$ & feature map of one sub-window, its rank-scored features for step $j$, their encoded form entering cell step $t$ \\
$\rho$, $v_i$, $\psi$, $B$, $\varrho$ & log returns, volatility, statistical factors, loadings and residual returns of the sub-window risk model \\
$S_t$, $R_t$, $S_0$, $R_0$ & stock state ($N\times d$), relation state ($N\times r$), their learned initial values \\
$\bar S$, $U_t$, $\beta_t$, $C_t$ & normalised previous stock state, merged representation, relation gate, relation candidate $\tanh(\mathrm{MLP}[U_t;\bar S])$ \\
$\Delta_t$, $\lambda$, $\eta$ & decoder update, per-channel retention in $(0,1)^d$, per-channel gain \\
$\mathcal A_{kj}$, $\mathcal B_{ik}$, $\mathcal M_h$, $\lambda_{\mathrm{in}}$, $\lambda_{\mathrm{out}}$ & attention weights of hop 1 (stocks to factors) and hop 2 (factors to stocks), their per-head product, relation-bias strengths \\
$f$, $s_1$, $s_2$ & forecast head and the two selection heads read from $S_{\Tc}$ \\
$Z_t$, $B_t$, $\gamma$, $\gamma_R$ & volatility and momentum exposures, statistical loadings, adjustment strengths for the loadings and for $R_{\Tc}$ \\
$\mathcal N_G(f)$, $e_t$ & residual of $f$ regressed on $[\mathbf 1,G]$, exposure-adjusted forecast (Eq.~\ref{eq:neutral}) \\
$K$, $c$, $\delta$, $p$ & top-$K$ slots, cap of the standardised forecast, slot increment, volatility power of the first selection target \\
$\tilde y_t$, $\hat y_t$, $P_R$, $\mathcal L_{\mathrm{rel}}$ & standardised next-day cross-section, its direction, projector onto $\mathrm{span}(R)$, relation loss \\
$\ic_t$, $D_t$, $\tilde s_t$ & daily Pearson correlation, return dispersion $\|y_t-\bar y_t\mathbf 1\|$, unit-norm centred score weights \\
$x_k$, $G_k$, $A_k$, $\Xi_k$ & joint state, its step Jacobian, the carry part and the learned part (Theorem~\ref{thm:gradient}) \\
$\mathcal D$, $\theta_i$, $\vartheta_i$ & rescaling of a stock's price columns and volume group (Proposition~\ref{prop:invariance}) \\
$\omega_i$, $n_i(T)$ & last-step share and finite-window effective sample size of the carry coefficients (Proposition~\ref{prop:share}) \\
$J$ & selection criterion $\min_q(\text{validation }q)/(\text{reference }q)$ \\
$\ell_{t,i}$, $M_i$ & benchmark level $P_{t,i}/M_i$ and the full-series price maximum (Proposition~\ref{prop:leak}) \\
\bottomrule
\end{tabular}
\end{table}
\begin{table}[H]
\caption{The feature map $\Phi$ of one core step, per stock. Groups (f)--(h) are optional; \texttt{--no\_levels} removes (c).
The other groups are ratio-based, subject to the numerical qualifications in Proposition~\ref{prop:invariance}.}
\label{tab:groups}
\centering
\small
\begin{tabular}{>{\raggedright\arraybackslash}p{3.0cm}>{\raggedright\arraybackslash}p{8.6cm}c}
\toprule
Group & Features & Count \\
\midrule
(a) window-relative values & price columns relative to the sub-window's last close; other columns relative to their own mean over it; logs, clipped & $F$ \\
(b) last moves & the last return and the last residual return & 2 \\
(c) levels & the file's own values on that day & $F$ \\
(d) volatility, return shares & $v_i$; share of history days with return $\ge0$ and with return $=0$ & 3 \\
(f) reversal strength & lag-1 autocorrelation $\kappa_i$ of the residual returns; the AR(1) forecast $\kappa_i\varrho_{L,i}$ & 2 \\
(g) characteristics & $\rho_{L,i}/\upsilon_i$, $|\rho_{L,i}/\upsilon_i|$ ($\upsilon_i$ the mean absolute return), the same for the residual, market beta, residual variance share & 6 \\
(h) open/high/low/volume & deviations from the window mean of $\log H/L$, $\log C/H$, $\log C/L$, $\log C/O$, the overnight gap; $\log V/\mathrm{MA}_5$, $\log V/\mathrm{MA}_{20}$ & 7 \\
\bottomrule
\end{tabular}

\end{table}
\begin{figure}[H]
\centering
\includegraphics[width=\linewidth]{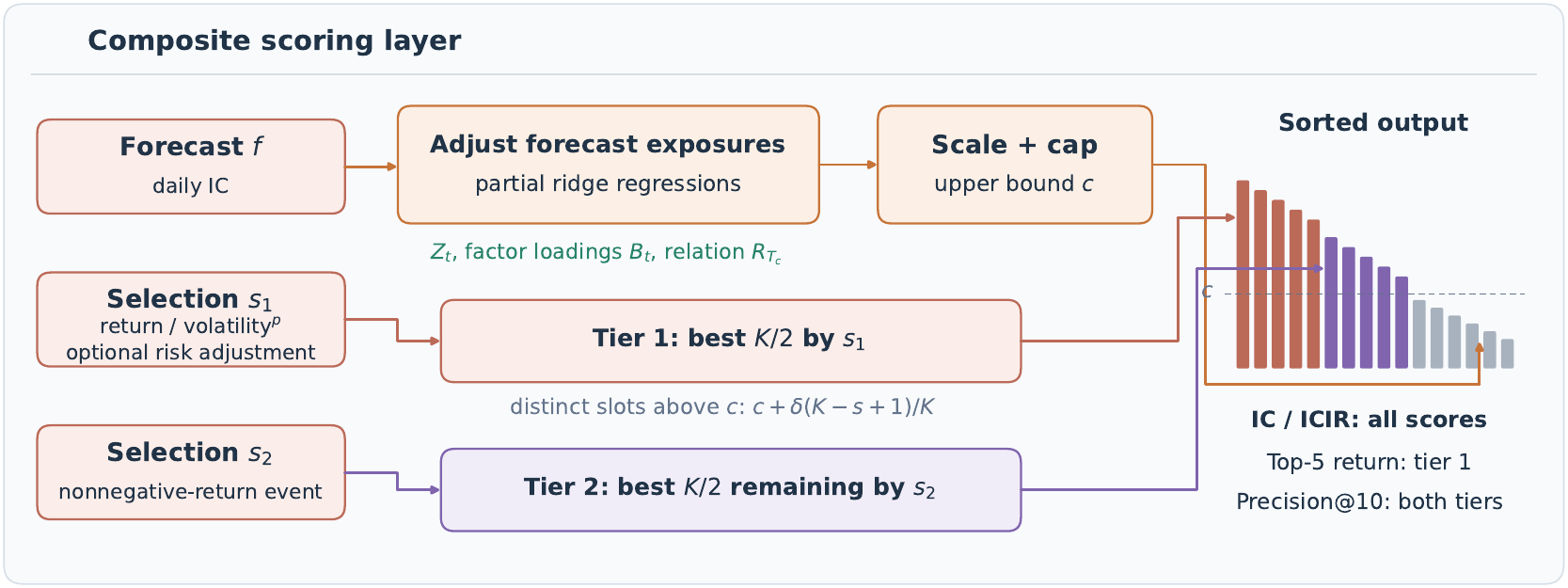}
\caption{The scoring layer (Section~\ref{sec:scoring}): the forecast is adjusted for exposures, standardised and
capped; the top-$K$ slots are filled tier by tier from the two selection heads; IC and ICIR use the entire composite score, while
top-of-ranking metrics depend on the selected tiers.}
\label{fig:scoring}
\end{figure}

\section{Data and splits}
\label{app:data}
\begin{table}[H]
\caption{Splits, the benchmarks' own. The first $L+\Tc-1=71$ days of a file are inputs only.}
\label{tab:splits}
\centering
\small
\setlength{\tabcolsep}{4pt}
\begin{tabular}{>{\raggedright\arraybackslash}p{3.4cm}>{\raggedright\arraybackslash}p{3.4cm}>{\raggedright\arraybackslash}p{2.2cm}>{\raggedright\arraybackslash}p{3.5cm}}
\toprule
Dataset (stocks) & Training targets & Validation & Test \\
\midrule
NASDAQ (1026), both benchmarks & 2013-04-16 to 2015-12-31 & 2016 (252 days) & 2017-01-03 to 2017-12-08 (237 days) \\
NYSE (1737), both benchmarks & 2013-04-16 to 2015-12-31 & 2016 (252 days) & 2017 (236--237 days) \\
S\&P500 (474), StockMixer & about 935 days from 2016 & 253 days (2020) & 352 days (2021-01 to 2022-05) \\
\bottomrule
\end{tabular}

\end{table}
NASDAQ and NYSE of the two benchmarks are the same prices (they agree to $5\times10^{-7}$ after normalisation) with
identical masks; the stock-selection benchmark adds open, high, low, volume and moving-average columns, and its loader
drops the last NYSE test day. We use each benchmark's own files for its comparison, so the StockMixer rows read only the
five close columns.

\section{Hyperparameter selection procedure}
\label{app:selection}
\paragraph{Scope of the record.} This section describes the staged selection procedure and summarises its
reported candidate scores. The candidates are the target of $s_1$ ($p\in\{1,0.5\}$) and the ListNet term, then the
risk model of the window (1, 5 or 10 statistical factors; root-mean-square or mean-absolute volatility), and on
S\&P500 also the optional input/loss groups, the lookback, the training length and $\gamma_R$. It is not a complete executable search log; the submitted release contains the selected
recipes and five checkpoint records, as described in the reproducibility statement.

\paragraph{Configurations.} $\Tc=8$, $L=64$, $d=64$, $r=16$, 4 heads, one encoder and two decoder layers, about
$2.2\times10^5$ parameters; a run takes 3--12 minutes and 3--9 GB on one RTX~3090. The selected hyperparameters
(Section~\ref{sec:selection}; command lines below) are: NASDAQ and NYSE, all 25 columns, $p=0.5$, no ListNet, 10 or 5
statistical factors at $\gamma=0.5$, no refit, the relation loss at weight 1 with $\gamma_R=0.5$ and the neutral
selection head; S\&P500, $p=0.5$, one fully removed factor, refit on training plus validation, the relation loss at
weight 1 with $\gamma_R=0$. The \laf\ rows use the same configuration without the level group (on S\&P500 the rule
selected ListNet there). The head, ListNet and risk-model hyperparameters below were selected on the configuration
without the relation-state mechanisms (the diagnosis model of Section~\ref{sec:probe}) and carried over unchanged;
the relation-state mechanisms and $\gamma_R$ were selected afterwards by the same rule (Appendix~\ref{app:relation}).

Base recipe for every dataset: $\Tc=8$, $L=64$, 5 factors removed from the input returns, cap $c=2$, deep-supervision
weight 0.3, recovered closes, groups (f) and (g), momentum neutralisation, normal scores, soft top-$K$ terms (0.1, 0.2),
auxiliary output (1.0). The validation record follows in Section~\ref{app:searchrecord}.
\begin{itemize}[leftmargin=1.2em,itemsep=1pt]
\item \textbf{NASDAQ} (stock-selection files, $J$ on IRR/SR, 3 seeds): $p=0.5$ without ListNet, then 10 factors
($\gamma=0.5$), RMS volatility; refit rejected on the fold-1 check.
\item \textbf{NYSE}: $p=0.5$ without ListNet, then 5 factors ($\gamma=0.5$) with mean-absolute volatility; refit rejected.
\end{itemize}

\paragraph{Command-line additions to the base recipe.}
The following switches supplement the base settings above. For StockMixer-file NASDAQ and NYSE, omit
\texttt{--features all}. The repository README gives the complete training entry points.
\begin{description}[leftmargin=0pt,labelindent=0pt,style=nextline,labelwidth=0pt,labelsep=0pt,itemsep=6pt]
\item[NASDAQ]
{\footnotesize\ttfamily\raggedright
--features all --select\_vol\_power 0.5 --factor\_k 10\\
--factor\_gamma 0.5 --rel\_loss\_weight 1.0 --rel\_gamma 0.5 --rel\_select\par}
\item[NYSE]
{\footnotesize\ttfamily\raggedright
--features all --select\_vol\_power 0.5 --factor\_k 5\\
--factor\_gamma 0.5 --vol\_stat mad --rel\_loss\_weight 1.0\\
--rel\_gamma 0.5 --rel\_select\par}
\item[S\&P500, as given]
{\footnotesize\ttfamily\raggedright
--select\_vol\_power 0.5 --factor\_k 1 --factor\_gamma 1\\
--vol\_stat mad --refit\_epoch 12 --rel\_loss\_weight 1.0 --rel\_gamma 0\par}
\item[S\&P500, no levels]
{\footnotesize\ttfamily\raggedright
--select\_vol\_power 0.5 --listnet\_weight 0.5 --factor\_k 1\\
--factor\_gamma 1 --refit\_epoch 18 --rel\_loss\_weight 1.0\\
--rel\_gamma 0 --no\_levels\par}
\end{description}

\clearpage
\subsection{Validation search record}
\label{app:searchrecord}
The S\&P500 search uses two validation years and two seeds per candidate: mean $J$ for the as-given setting,
and the worse of the two years for no levels. Codes P/F denote plain/full feature groups, s/r denote
$p=1/0.5$, and n/l denote ListNet off/on. Bold marks the retained choice. On the no-level runs, stages 3--6
kept their defaults. These are the reported candidate summaries, not a complete executable search archive.

\begin{table}[H]
\caption{S\&P500 validation candidates and scores $J$, grouped by selection stage.}
\label{tab:searchrecord}
\centering
\normalsize
\setlength{\tabcolsep}{5pt}
\renewcommand{\arraystretch}{1.4}
\begin{tabularx}{\linewidth}{@{}l>{\raggedright\arraybackslash}X>{\raggedright\arraybackslash}X@{}}
\toprule
Stage & As given & No levels\\
\midrule
1 & Psn 0.956, Psl 0.929, Prn 0.956, Prl 0.930, Fsn 0.912, Fsl 0.899, \textbf{Frn 0.979}, Frl 0.931
  & Psn 0.307, Psl 0.292, Prn 0.292, Prl 0.310, Fsn 0.315, Fsl 0.317, Frn 0.288, \textbf{Frl 0.382}\\
\addlinespace[6pt]
2 & k5 0.930, k1 0.942, k10 0.946, k5mad 0.928, \textbf{k1mad 0.971}
  & k5 0.322, \textbf{k1 0.350}, k10 0.322, k5mad 0.242, k1mad 0.280\\
\addlinespace[6pt]
3 & \textbf{w64 0.971}, w32 0.936, w128 0.910, e12 0.936
  & \textbf{w64 0.350}, w32 0.306, w128 0.155, e12 0.222\\
\addlinespace[6pt]
4 & \textbf{t0 0.971}, e40 0.952, lr3 0.926, wd1 0.947, keep1 0.940
  & \textbf{t0 0.350}, e40 0.325, lr3 0.224, wd1 0.228, keep1 0.277\\
\addlinespace[6pt]
5 & \textbf{i0 0.971}, r0 0.853, r10 0.946, d32 0.942, g1 0.971
  & \textbf{i0 0.350}, r0 0.248, r10 0.285, d32 0.242, g1 0.350\\
\addlinespace[6pt]
6 & \textbf{all 0.971}, last2 0.903, last2w32 0.797
  & \textbf{all 0.350}, last2 0.228, last2w32 0.052\\
\bottomrule
\end{tabularx}
\end{table}
\paragraph{Earlier-fold refit check.}
For the as-given setting, train-only scores 0.983 and refit scores 1.009; refitting is adopted at epoch 12.
For no levels, the reported comparison is refit 0.640 versus train-only 0.598; refitting is adopted at epoch 18.
The refit procedure is specified in Section~\ref{sec:selection}.

\clearpage
\section{Results overview}
\label{app:glance}
\begin{table}[H]
\caption{Seed variability. Panel (a): standard errors across the three seeds of Tables~\ref{tab:sspt}
and~\ref{tab:mixer}; panel (b): the same for the repeated arms of Table~\ref{tab:ablation}; panel (c): the
per-seed test values behind the main means. These quantify seed variability, not uncertainty across market
periods or significance relative to the published baselines. Single-seed arms have no reported standard error.}
\label{tab:se}
\centering
\small
\setlength{\tabcolsep}{4pt}
\begin{tabularx}{\linewidth}{@{}l>{\raggedright\arraybackslash}p{3.0cm}XX@{}}
\toprule
\multicolumn{4}{@{}l}{\textbf{(a) Main comparisons}}\\[3pt]
Dataset & Metric order & As given & No levels\\
\midrule
NASDAQ & IRR / SR & 0.09 / 0.34 & 0.09 / 0.22 \\
NYSE & IRR / SR & 0.12 / 1.35 & 0.14 / 0.38 \\
\addlinespace[5pt]
NASDAQ & IC / ICIR / prec@10 / SR & 0.0004 / 0.016 / 0.001 / 0.29 & 0.0006 / 0.014 / 0.003 / 0.55 \\
NYSE & IC / ICIR / prec@10 / SR & 0.0005 / 0.025 / 0.005 / 1.02 & 0.0006 / 0.010 / 0.005 / 1.43 \\
S\&P500 & IC / ICIR / prec@10 / SR & 0.0007 / 0.004 / 0.001 / 0.06 & 0.0009 / 0.006 / 0.003 / 0.04 \\
\bottomrule
\end{tabularx}
\par\vspace{9pt}
\begin{tabularx}{\linewidth}{@{}>{\raggedright\arraybackslash}Xll@{}}
\toprule
\multicolumn{3}{@{}l}{\textbf{(b) Module ablations}; metric order: IRR / SR / IC}\\[3pt]
Variant & NASDAQ & NYSE\\
\midrule
RRST (full) & 0.09 / 0.34 / 0.000 & 0.12 / 1.35 / 0.001 \\
overwriting state ($\lambda=0$) & 0.08 / 0.41 / 0.001 & 0.13 / 0.44 / 0.001 \\
single step ($T_c=1$) & 0.12 / 0.49 / 0.000 & 0.13 / 1.73 / 0.000 \\
whole-window features (non-causal) & 0.05 / 0.38 / 0.001 & 0.14 / 0.40 / 0.000 \\
no relation loss & 0.12 / 0.34 / 0.001 & 0.23 / 1.88 / 0.000 \\
not used by the scoring layer & 0.09 / 0.43 / 0.000 & 0.06 / 1.22 / 0.001 \\
no cross-stock attention & 0.04 / 0.26 / 0.001 & 0.14 / 0.29 / 0.000 \\
\bottomrule
\end{tabularx}
\par\vspace{9pt}
{\scriptsize
\setlength{\tabcolsep}{2.5pt}\begin{tabular}{@{}lllllll@{}}
\toprule
\multicolumn{7}{@{}l}{\textbf{(c) Per-seed test values} (seeds 0 / 1 / 2) behind the means of Tables~\ref{tab:sspt} and~\ref{tab:mixer}}\\[3pt]
& & \multicolumn{3}{l}{stock-selection files} & \multicolumn{2}{l}{StockMixer files}\\
Dataset & Setting & IRR & SR & IC & IC & SR\\
\midrule
NASDAQ & as given & 0.82 / 0.80 / 1.07 & 4.19 / 4.08 / 5.16 & 0.0654 / 0.0659 / 0.0664 & 0.0599 / 0.0592 / 0.0605 & 2.18 / 3.20 / 2.74 \\
NASDAQ & no levels & 1.02 / 0.87 / 1.17 & 4.61 / 4.29 / 5.05 & 0.0329 / 0.0320 / 0.0311 & 0.0214 / 0.0203 / 0.0222 & 3.43 / 1.95 / 3.74 \\
NYSE & as given & 0.68 / 1.04 / 1.02 & 9.71 / 5.77 / 5.58 & 0.0637 / 0.0651 / 0.0653 & 0.0606 / 0.0621 / 0.0613 & 5.01 / 8.09 / 5.03 \\
NYSE & no levels & 1.42 / 1.32 / 0.97 & 5.15 / 6.39 / 5.40 & 0.0391 / 0.0388 / 0.0373 & 0.0351 / 0.0350 / 0.0367 & 8.42 / 3.94 / 8.01 \\
S\&P500 & as given & -- & -- & -- & 0.0462 / 0.0472 / 0.0485 & 1.36 / 1.55 / 1.49 \\
S\&P500 & no levels & -- & -- & -- & 0.0048 / 0.0079 / 0.0067 & $-0.18$ / $-0.06$ / $-0.09$ \\
\bottomrule
\end{tabular}}
\end{table}
\begin{table}[H]
\caption{Block-bootstrap intervals over the test days, computed from the final checkpoints (seed 0 is released; seeds
1--2 are the other two runs of Tables~\ref{tab:sspt} and~\ref{tab:mixer}). The daily IC, top-10 hit and top-5 return
series of the three seeds are resampled jointly in circular blocks of 10 trading days (2000 resamples) and the
seed-mean statistic is recomputed; cells give the point estimate and the 2.5--97.5\% percentile interval. Bold: the
whole interval lies above the published value. The intervals describe the sampling variability of one test period,
not other market regimes.}
\label{tab:boot}
\centering
\scriptsize
\setlength{\tabcolsep}{3pt}
\begin{tabular}{llcc}
\toprule
\multicolumn{4}{@{}l}{\textbf{(a) Stock-selection files}: top-5 IRR and SR (published best $0.82$ / $2.32$ on NASDAQ, $0.79$ / $2.35$ on NYSE)}\\[2pt]
Dataset & Setting & IRR & SR \\
\midrule
NASDAQ & as given & $0.90$ [$0.50$, $1.44$] & $\mathbf{4.48}$ [$2.82$, $6.24$] \\
NASDAQ & no levels & $1.02$ [$0.61$, $1.53$] & $\mathbf{4.65}$ [$3.15$, $6.12$] \\
NYSE & as given & $0.92$ [$0.67$, $1.34$] & $\mathbf{7.02}$ [$5.76$, $12.70$] \\
NYSE & no levels & $\mathbf{1.24}$ [$0.85$, $2.05$] & $\mathbf{5.65}$ [$4.40$, $12.71$] \\
\bottomrule
\end{tabular}
\par\vspace{7pt}
\begin{tabular}{llcccc}
\toprule
\multicolumn{6}{@{}l}{\textbf{(b) StockMixer files}: IC, ICIR, prec@10 and top-5 SR (published values in Table~\ref{tab:mixer})}\\[2pt]
Dataset & Setting & IC & ICIR & prec@10 & SR \\
\midrule
NASDAQ & as given & $\mathbf{0.060}$ [$0.052$, $0.068$] & $\mathbf{1.11}$ [$0.96$, $1.28$] & $\mathbf{0.613}$ [$0.589$, $0.636$] & $2.71$ [$1.00$, $5.18$] \\
NASDAQ & no levels & $0.021$ [$0.015$, $0.027$] & $0.37$ [$0.27$, $0.48$] & $\mathbf{0.610}$ [$0.587$, $0.633$] & $\mathbf{3.04}$ [$1.64$, $4.75$] \\
NYSE & as given & $\mathbf{0.061}$ [$0.057$, $0.067$] & $\mathbf{1.33}$ [$1.22$, $1.48$] & $\mathbf{0.746}$ [$0.731$, $0.762$] & $\mathbf{6.05}$ [$4.80$, $10.69$] \\
NYSE & no levels & $\mathbf{0.036}$ [$0.030$, $0.042$] & $\mathbf{0.74}$ [$0.61$, $0.90$] & $\mathbf{0.740}$ [$0.722$, $0.759$] & $\mathbf{6.79}$ [$5.40$, $9.41$] \\
S\&P500 & as given & $0.047$ [$0.038$, $0.058$] & $\mathbf{0.49}$ [$0.38$, $0.61$] & $0.547$ [$0.519$, $0.576$] & $1.47$ [$-0.03$, $3.13$] \\
S\&P500 & no levels & $0.007$ [$-0.004$, $0.016$] & $0.06$ [$-0.03$, $0.16$] & $0.528$ [$0.503$, $0.553$] & $-0.11$ [$-1.53$, $1.40$] \\
\bottomrule
\end{tabular}
\end{table}
\begin{figure}[H]
\centering
\includegraphics[width=\linewidth]{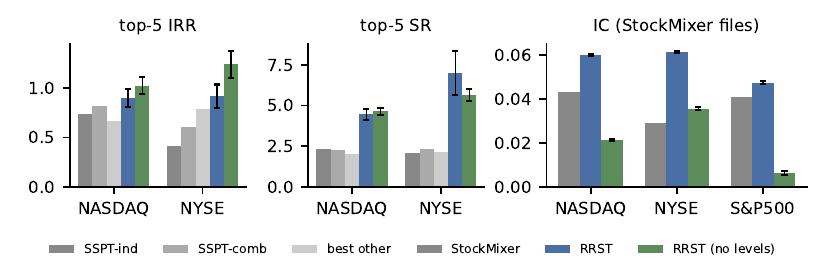}
\caption{Both benchmarks at a glance. Left, centre: top-5 IRR and SR on the stock-selection benchmark against the three
strongest reported values; right: IC on the StockMixer files. Error bars: s.e.\ over 3 seeds.}
\label{fig:benchmarks}
\end{figure}
\begin{table}[H]
\caption{Paired block-bootstrap differences over the test days, full model minus ablation arm (positive: the arm
costs), for top-5 IRR, SR and IC, computed from the checkpoints of Table~\ref{tab:ablation} on the same resampled
days for both models (circular 10-day blocks, 2000 resamples). Arms marked $^\dagger$ are paired seed by seed over
three seeds; single-seed arms are compared with the three-seed mean of the full model on the same days. Cells give
the point difference and the 2.5--97.5\% percentile interval; bold: the interval excludes zero.}
\label{tab:pairboot}
\centering
\scriptsize
\setlength{\tabcolsep}{3pt}
\renewcommand{\arraystretch}{1.05}
\begin{tabular}{lccc}
\toprule
\multicolumn{4}{@{}l}{\textbf{(a) NASDAQ}, stock-selection files}\\[2pt]
Variant & IRR & SR & IC \\
\midrule
cell: overwriting state ($\lambda=0$)$^\dagger$ & $+0.21$ [$-0.07$, $+0.52$] & $+0.95$ [$-0.31$, $+1.97$] & $0.000$ [$-0.001$, $+0.001$] \\
cell: shared retention ($\lambda\equiv0.9$) & $-0.29$ [$-0.85$, $+0.15$] & $-0.23$ [$-1.75$, $+1.29$] & $-0.001$ [$-0.002$, $+0.001$] \\
sub-windows: single step ($T_c=1$)$^\dagger$ & $+0.09$ [$-0.23$, $+0.43$] & $+0.30$ [$-1.06$, $+1.45$] & $\mathbf{+0.002}$ [$+0.001$, $+0.003$] \\
sub-windows: whole-window features$^\dagger$ & $+0.23$ [$-0.02$, $+0.52$] & $+0.83$ [$-0.23$, $+1.75$] & $0.000$ [$-0.001$, $+0.001$] \\
relation state frozen ($R_t\equiv R_0$) & $+0.03$ [$-0.45$, $+0.48$] & $+0.90$ [$-0.60$, $+2.08$] & $\mathbf{-0.002}$ [$-0.003$, $0.000$] \\
relation state: no relation loss$^\dagger$ & $+0.05$ [$-0.27$, $+0.33$] & $+0.14$ [$-0.90$, $+0.98$] & $0.000$ [$-0.001$, $+0.001$] \\
relation state: not used by the scoring layer$^\dagger$ & $+0.22$ [$-0.08$, $+0.56$] & $+1.05$ [$-0.59$, $+2.27$] & $\mathbf{-0.002}$ [$-0.003$, $0.000$] \\
attention: no relation bias & $-0.04$ [$-0.49$, $+0.33$] & $+0.18$ [$-1.44$, $+1.54$] & $0.000$ [$-0.001$, $+0.002$] \\
attention: no cross-stock attention$^\dagger$ & $+0.25$ [$-0.13$, $+0.61$] & $\mathbf{+1.44}$ [$+0.14$, $+2.68$] & $\mathbf{+0.003}$ [$+0.001$, $+0.005$] \\
training: no deep supervision & $+0.01$ [$-0.38$, $+0.36$] & $+0.02$ [$-1.62$, $+1.47$] & $-0.001$ [$-0.002$, $+0.001$] \\
\bottomrule
\end{tabular}
\par\vspace{7pt}
\begin{tabular}{lccc}
\toprule
\multicolumn{4}{@{}l}{\textbf{(b) NYSE}, stock-selection files}\\[2pt]
Variant & IRR & SR & IC \\
\midrule
cell: overwriting state ($\lambda=0$)$^\dagger$ & $\mathbf{-0.22}$ [$-0.70$, $-0.01$] & $+1.71$ [$-0.77$, $+2.89$] & $+0.001$ [$0.000$, $+0.002$] \\
cell: shared retention ($\lambda\equiv0.9$) & $-0.01$ [$-0.24$, $+0.36$] & $-3.21$ [$-4.83$, $+1.85$] & $\mathbf{+0.003}$ [$0.000$, $+0.005$] \\
sub-windows: single step ($T_c=1$)$^\dagger$ & $+0.05$ [$-0.07$, $+0.17$] & $-0.17$ [$-0.90$, $+1.04$] & $+0.001$ [$0.000$, $+0.003$] \\
sub-windows: whole-window features$^\dagger$ & $-0.08$ [$-0.51$, $+0.14$] & $+2.18$ [$-0.05$, $+3.24$] & $\mathbf{+0.001}$ [$0.000$, $+0.003$] \\
relation state frozen ($R_t\equiv R_0$) & $+0.25$ [$-0.01$, $+0.71$] & $-3.39$ [$-5.12$, $+2.04$] & $+0.001$ [$-0.001$, $+0.003$] \\
relation state: no relation loss$^\dagger$ & $-0.14$ [$-0.78$, $+0.11$] & $+0.47$ [$-0.83$, $+4.76$] & $0.000$ [$-0.002$, $+0.001$] \\
relation state: not used by the scoring layer$^\dagger$ & $\mathbf{+0.25}$ [$+0.01$, $+0.69$] & $-2.72$ [$-4.12$, $+2.56$] & $+0.001$ [$0.000$, $+0.003$] \\
attention: no relation bias & $+0.05$ [$-0.19$, $+0.22$] & $+2.02$ [$-0.61$, $+2.83$] & $0.000$ [$-0.001$, $+0.001$] \\
attention: no cross-stock attention$^\dagger$ & $\mathbf{-0.23}$ [$-0.73$, $0.00$] & $+1.70$ [$-0.71$, $+2.56$] & $0.000$ [$-0.001$, $+0.001$] \\
training: no deep supervision & $+0.20$ [$-0.05$, $+0.65$] & $-4.67$ [$-6.56$, $+0.41$] & $\mathbf{+0.002}$ [$+0.001$, $+0.003$] \\
\bottomrule
\end{tabular}
\end{table}

\clearpage
\section{Measuring the level leak}
\label{app:leak}
\begin{figure}[H]
\centering
\includegraphics[width=\linewidth]{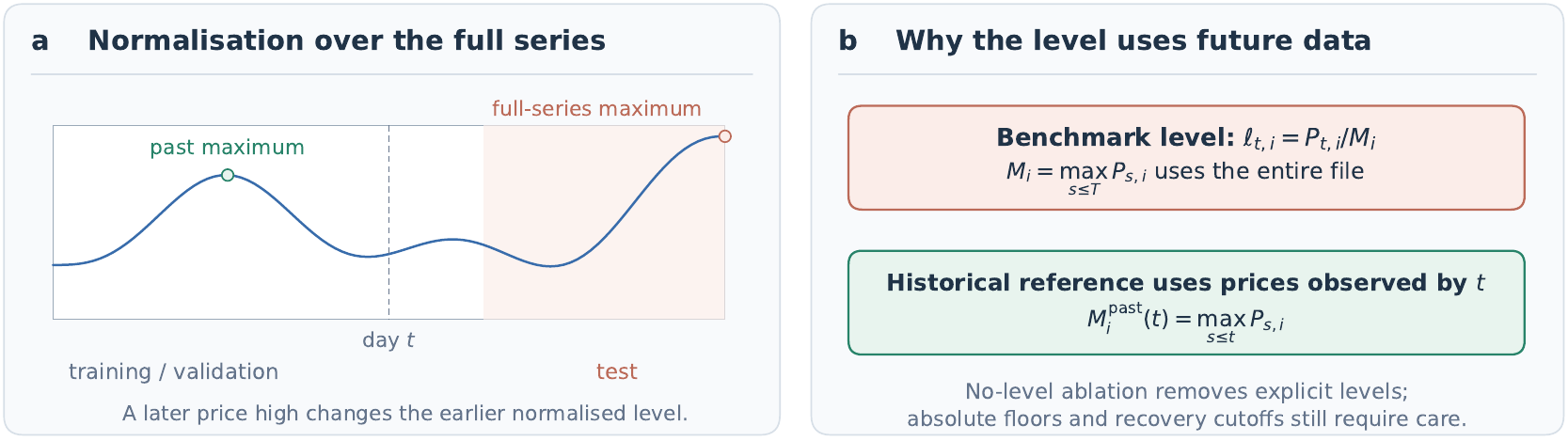}
\caption{Full-series and historical normalisation. Fixed normalisers cancel in idealised ratios; the
implemented no-level ablation retains the numerical qualifications of Section~\ref{sec:audit}.}
\label{fig:overview_leak}
\end{figure}
\begin{figure}[H]
\centering
\includegraphics[width=0.6\linewidth]{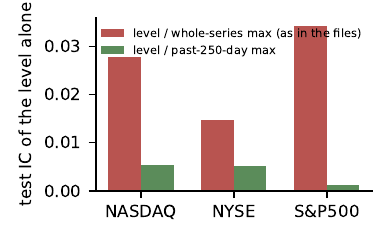}
\caption{Test IC of the single feature $-\ell_{t-1,i}$ (level over the whole-series maximum, as in the files) and of
a causal rolling reference (over the maximum of the previous 250 days). The rolling reference differs
from the expanding historical maximum in Proposition~\ref{prop:leak}.}
\label{fig:leak}
\end{figure}
On S\&P500 by period (training / validation / test) the leak feature has IC $0.041$ / $0.034$ / $0.034$; among past-only
one-feature signals the largest test-period IC is the 1-day reversal at $0.016$.

\section{Gradient probe of the recurrence}
\label{app:probe}
\begin{table}[H]
\caption{Gradient probe on the selected models (seed 0, validation days): share of the forecast's input gradient by
core step (oldest to newest). The last column is $\|\partial f/\partial S_1\|/\|\partial f/\partial S_8\|$.}
\label{tab:probe}
\centering
\footnotesize
\setlength{\tabcolsep}{3pt}
\begin{tabular}{lccccccccc}
\toprule
Dataset & \multicolumn{8}{c}{input gradient share by step} & ratio \\
\midrule
NASDAQ & .014 & .016 & .022 & .031 & .050 & .084 & .166 & .618 & 0.062 \\
NYSE & .024 & .025 & .029 & .037 & .052 & .065 & .135 & .634 & 0.055 \\
S\&P500 & .099 & .044 & .047 & .055 & .066 & .085 & .119 & .485 & 0.117 \\
\midrule
\multicolumn{10}{l}{\emph{Ablated cells, NASDAQ (state-path norms $\|\partial f/\partial S_t\|$ by step, then the ratio)}} \\
overwriting cell & 6.8e-6 & 8.7e-6 & 1.7e-5 & 3.4e-5 & 7.7e-5 & 2.1e-4 & 6.8e-4 & 2.5e-3 & 0.0028 \\
shared $\lambda\equiv0.9$ & 6.3e-4 & 6.5e-4 & 7.0e-4 & 7.7e-4 & 8.4e-4 & 9.1e-4 & 1.0e-3 & 1.4e-3 & 0.47 \\
\bottomrule
\end{tabular}

\end{table}

\clearpage
\section{Relation-state probes}
\label{app:relation}
The probes of Section~\ref{sec:probe} are computed on 40 validation days spread over the validation year, with the
model in inference mode and a trace of $R_t$ and $\beta_t$ at every core step.

\paragraph{Industry alignment.} For every
stock with an industry in the benchmark's own lists (113 groups on NASDAQ, 130 on NYSE; unassigned stocks excluded),
the share of its ten nearest neighbours by cosine similarity in $R$-space that are in the same industry, averaged over
stocks; the chance level is the share of same-industry stocks among all others, and the same statistic is computed for
the prior $R_0$, for a Gaussian random $R$ and for the return correlation over the last sub-window.

\paragraph{Explained variance.} With $\tilde y$ the next day's centred, volatility-standardised return vector over the valid stocks, the
statistic $1-\|(I-P_R)\tilde y\|^2/\|\tilde y\|^2$ for $R=R_{\Tc}$, $R_0$, a random $R$, and the $r$ leading
eigenvectors of the sub-window's return correlation matrix (a backward-looking factor model of the same rank).
\paragraph{Dynamics.} The mean gate $\beta_t$ and the relative change $\|R_t-R_{t-1}\|/\|R_t\|$ by step, and the mean
cosine between a stock's loadings on consecutive days. \paragraph{Interventions.} The validation metrics of the trained
model, of the same model with $R_t\equiv R_0$, with $\lambda_{\mathrm{in}}=\lambda_{\mathrm{out}}=0$, and, where the
scoring layer neutralises against $R_{\Tc}$, with that neutralisation switched off; no parameter is retrained during these interventions. The study used a dedicated probe script
and diagnosis models trained with $w_{\mathrm{rel}}=0$ and $\gamma_R=0$ for three seeds. These scripts, diagnosis checkpoints,
and individual probe records are not included in \texttt{RRST\_submit}; the procedures and aggregate measurements
are reported here.

\begin{figure}[H]
\centering
\includegraphics[width=\linewidth]{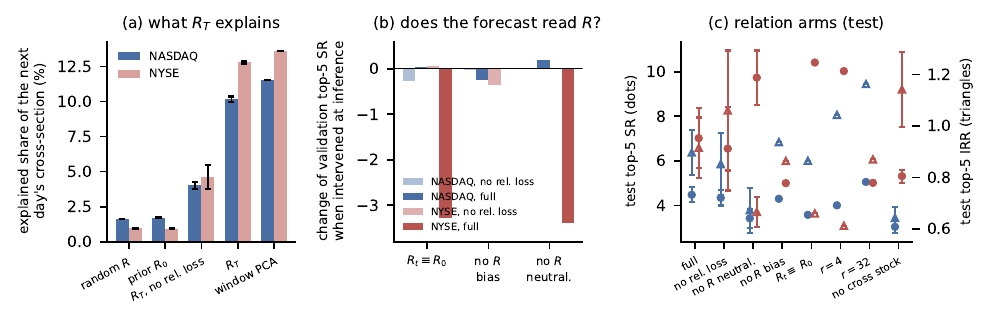}
\caption{Relation-state probes on validation days, final models (3 seeds) against the diagnosis models trained
without the relation loss. (a) Share of the next day's standardised cross-section explained by the projection onto
$\mathrm{span}(R_{\Tc})$, against a random $R$, the prior $R_0$ and the window's own PCA loadings. (b) Change of the
validation top-5 Sharpe ratio when, at inference, $R_t$ is frozen at $R_0$, the attention bias is removed, or the
neutralisation against $R_{\Tc}$ is switched off. (c) The relation arms of the ablation (test, one seed; the full
model three seeds).}
\label{fig:relation}
\end{figure}
\clearpage
\subsection{Selection of the relation-state mechanisms}
 The initial probes in Section~\ref{sec:probe} used the
model trained by ranking losses alone. We then screened, with one seed per candidate and validation data only,
the following relation mechanisms: the weight $w_{\mathrm{rel}}$ of the relation loss, the strength $\gamma_R$
at which the forecast is made neutral to $R_{\Tc}$, the same neutralisation of the first selection head (S), the
relation loss applied to every step's $R_j$ on its past target day (D), an attention whose two hops read the relation
state alone with no content logits (R), a larger initial bias strength, the relation state replacing the window's
statistical factors, and a relation module that reads the stock features without training them (detached).

\paragraph{Validation rule.} Table~\ref{tab:screens} scores every candidate by the rule of Section~\ref{sec:selection} with the seed-0
diagnosis model (the same configuration without these mechanisms) as the reference ($J=\min_q$ validation $q$ / reference $q$; the reference's own seeds score
$0.90$--$1.00$ on NASDAQ and $0.89$--$1.00$ on NYSE). The candidates within noise of the reference on NASDAQ were
re-run on NYSE, and the one with the highest mean $J$ was adopted; no candidate test metric entered the reported selection rule. 

\paragraph{S\&P500.} With hyperparameters chosen using two validation years, the strength of the mechanism was then screened the same
way (train-only runs, two seeds, two validation years, StockMixer references): $\gamma_R=0.5$ with the neutral
selection head scores $J=0.924$, $\gamma_R=0.3$ $0.881$, $\gamma_R=1$ $0.877$, $\gamma_R=0.5$ without the
selection head $0.866$, and $\gamma_R=0$ (relation loss kept, $R_{\Tc}$ not used by the scoring layer) $0.933$; the
$\gamma_R=0$ and $\gamma_R=0.5$ configurations with neutral selection tie within $0.01$,
and the tie goes to the higher validation IC, so S\&P500 runs with $\gamma_R=0$.
\begin{table}[H]
\caption{Relation-state mechanisms screened on validation data (seed 0). $w_{\mathrm{rel}}$: relation-loss weight; $\gamma_R$:
neutralisation strength; S: first selection head neutralised too; D: relation loss on every step; R: attention through
the relation state alone. Bold: adopted.}
\label{tab:screens}
\centering
\small
\setlength{\tabcolsep}{4pt}
\begin{tabular*}{\linewidth}{@{\extracolsep{\fill}}ccccclcc@{}}
\toprule
$w_{\mathrm{rel}}$ & $\gamma_R$ & S & D & R & other & $J$ NASDAQ & $J$ NYSE \\
\midrule
\textbf{1} & \textbf{0.5} & $\checkmark$ &  &  &  & \textbf{0.981} & \textbf{0.908} \\
1 & 0.5 & $\checkmark$ & $\checkmark$ &  & detached & 0.967 & -- \\
1 & 0.5 &  &  &  & detached & 0.964 & 0.807 \\
1 & 0.5 & $\checkmark$ & $\checkmark$ & $\checkmark$ & $\lambda$ init 3 & 0.962 & 0.860 \\
1 & 0.5 & $\checkmark$ &  &  & detached & 0.957 & 0.892 \\
1 & 0 &  &  & $\checkmark$ & $\lambda$ init 3 & 0.955 & 0.782 \\
1 & 0.3 &  &  &  & $\lambda$ init 3 & 0.944 & -- \\
1 & 0.5 & $\checkmark$ & $\checkmark$ &  &  & 0.932 & -- \\
1 & 0.5 &  & $\checkmark$ &  &  & 0.931 & -- \\
0.3 & 0 &  &  &  &  & 0.909 & -- \\
1 & 0.5 & $\checkmark$ &  &  & no statistical factors & 0.907 & -- \\
0.3 & 0.3 &  &  &  & $\lambda$ init 3 & 0.900 & -- \\
1 & 0.5 & $\checkmark$ &  & $\checkmark$ & $\lambda$ init 3 & 0.896 & -- \\
1 & 0 &  &  &  &  & 0.895 & -- \\
0 & 0.3 &  &  &  &  & 0.889 & -- \\
3 & 0.5 &  &  &  &  & 0.878 & -- \\
0.3 & 0.3 &  &  &  &  & 0.872 & -- \\
1 & 0.5 &  &  &  &  & 0.859 & -- \\
1 & 0.5 &  &  & $\checkmark$ & $\lambda$ init 3 & 0.854 & -- \\
1 & 0.5 &  &  &  & no statistical factors & 0.824 & -- \\
1 & 1 &  & $\checkmark$ &  & no statistical factors & 0.809 & -- \\
1 & 1 &  &  &  & no statistical factors & 0.801 & -- \\
1 & 0.3 &  &  &  & $\lambda$ init 3; detached & 0.742 & -- \\
\bottomrule
\end{tabular*}

\end{table}

\clearpage
\section{Additional ablations: input columns and the scoring layer}
\label{app:ablation_other}
\begin{table}[H]
\caption{Arms outside the model's modules (seed 0; the full model seeds 0--2): the scoring layer without the risk
neutralisation, without the tiered top-$K$ selection (the capped exposure-adjusted forecast alone), and the five close
columns as the only input; and the relation width $r$.}
\label{tab:ablation_other}
\centering
\footnotesize
\setlength{\tabcolsep}{3pt}
\begin{tabular}{lcc}
\toprule
Variant & NASDAQ: IRR / SR / IC & NYSE: IRR / SR / IC \\
\midrule
no risk neutralisation & 0.79 / 5.00 / 0.067 & 0.94 / 4.73 / 0.058 \\
no tiered selection (raw forecast) & 1.66 / 4.46 / 0.065 & 0.63 / 2.27 / 0.064 \\
close columns only & 0.45 / 3.16 / 0.060 & 0.75 / 8.21 / 0.060 \\
relation width $r=4$ & 1.04 / 4.00 / 0.066 & 0.61 / 10.03 / 0.063 \\
relation width $r=32$ & 1.16 / 5.05 / 0.065 & 0.87 / 5.01 / 0.065 \\
\bottomrule
\end{tabular}

\end{table}
Removing risk adjustment leaves NASDAQ IC similar and reduces NYSE IC by $0.007$ in this single-seed
comparison. The tiers improve NYSE SR ($7.0$ versus $2.3$ for the raw forecast) but reduce NASDAQ IRR, where
the raw forecast earns more at similar SR. Restricting inputs to five close-related columns reduces NASDAQ
IC by about $0.006$ and substantially reduces its top-5 return. These comparisons describe the reported arms;
they do not establish universal benefits for the scoring layer or feature groups.

\section{S\&P500: walk-forward refit and single-feature signals}
\label{app:wf}
\begin{figure}[H]
\centering
\includegraphics[width=\linewidth]{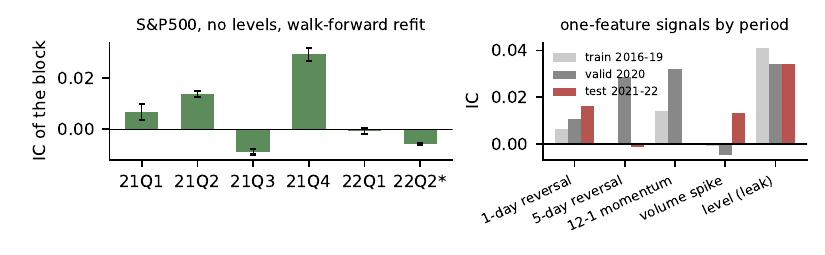}
\caption{S\&P500 without the level inputs. Left: IC per 63-day block of the walk-forward refit (3 seeds), each block
scored by a model retrained on every available eligible target day before it. Right: IC of one-feature past-only signals by period; the level
column (Section~\ref{sec:audit}) is the only one that persists.}
\label{fig:sp500}
\end{figure}

The test period is cut into blocks of 63 trading days. For each block the model is retrained from scratch on every day
before it (training, validation and the earlier test blocks) for the validated number of epochs (18 on S\&P500, \laf),
and scores the block; the blocks' scores are joined and evaluated exactly as a fixed-split run. Over 3 seeds this gives
IC $0.0066\pm0.0006$, ICIR $0.064\pm0.007$, prec@10 $0.524\pm0.002$ and SR $-0.14\pm0.18$; the per-block ICs (mean over
seeds) are $0.007$, $0.014$, $-0.009$, $0.029$, $-0.001$, $-0.006$. This is a training protocol, not a model change,
and the configuration is fixed before the test period; because published numbers use the fixed split, it is reported apart from
them.

\end{document}

%% file: math_commands.tex
\usepackage{amsmath,amsfonts,bm}

\def\eqref#1{equation~\ref{#1}}

\def\1{\bm{1}}

\DeclareMathAlphabet{\mathsfit}{\encodingdefault}{\sfdefault}{m}{sl}
\SetMathAlphabet{\mathsfit}{bold}{\encodingdefault}{\sfdefault}{bx}{n}

